\newif\ifarxiv

\arxivtrue  

\ifarxiv
    \documentclass[aps,pra,preprint, 12pt, superscriptaddress]{revtex4-2}
\else
    \documentclass[a4paper,fleqn]{cas-sc}
\fi

\usepackage{acronym}
\usepackage{comment}
\usepackage{graphicx}
\usepackage{subcaption}
\DeclareCaptionJustification{rtx}{\leftskip0pt\rightskip0pt\parfillskip0pt plus 1fil}
\usepackage{textgreek}
\usepackage{lineno}
\usepackage{amsmath,amssymb}
\usepackage{xcolor}
\usepackage{booktabs}

\ifarxiv
    \usepackage{etoolbox}
    \usepackage{xspace}
    \def\tsc#1{\csdef{#1}{\textsc{\lowercase{#1}}\xspace}}

    \newcommand{\tnotemark}[1][]{}
    \newcommand{\tnotetext}[2][]{}
    \newcommand{\cormark}[1][]{}
    \newcommand{\cortext}[2][]{}
    \newcommand{\fnmark}[1][]{}
    \newcommand{\fntext}[2][]{}
    \newcommand{\shorttitle}[1]{}
    \newcommand{\shortauthors}[1]{}
    \newcommand{\ead}[2][]{}
    \newcommand{\credit}[1]{}
    \newcommand{\printcredits}{}

    \let\revtexaffiliation\affiliation
    \newcommand{\casaffiliation}[2][]{}
    \let\affiliation\casaffiliation

    \excludecomment{highlights}
    \excludecomment{keywords}

\else
    \usepackage[numbers]{natbib}
\fi

\ifarxiv\else    
    \def\tsc#1{\csdef{#1}{\textsc{\lowercase{#1}}\xspace}}
    \fi
    \tsc{WGM}
    \tsc{QE}

\usepackage[colorlinks=true,linkcolor=blue,citecolor=blue,urlcolor=blue]{hyperref}
\begin{document}


\shorttitle{}    

\shortauthors{}  

\ifarxiv
    \title{Detectors and data acquisition for muon-catalyzed fusion events in the MuFusE diamond anvil cell}
\else
    \title[mode = title]{Detectors and data acquisition for muon-catalyzed fusion events in the MuFusE diamond anvil cell}
\fi

\ifarxiv
    \let\affiliation\revtexaffiliation

\author{D.~Mayer}
    \email{dmayer@acceleron.energy}
    \affiliation{Acceleron Fusion, Inc., Cambridge, MA 02139, USA}
\author{H.~P.~Binney}
    \affiliation{Acceleron Fusion, Inc., Cambridge, MA 02139, USA}
\author{S.~Varner}
    \affiliation{Acceleron Fusion, Inc., Cambridge, MA 02139, USA}
    \affiliation{NK Labs, LLC, Cambridge, MA 02139, USA}
\author{M.~Khandaker}
    \affiliation{Acceleron Fusion, Inc., Cambridge, MA 02139, USA}
    \affiliation{NK Labs, LLC, Cambridge, MA 02139, USA}
    \affiliation{Northeastern University, Boston, MA 02115, USA}
\author{E.~Koukina}
    \affiliation{Acceleron Fusion, Inc., Cambridge, MA 02139, USA}
\author{P.~C.~McDaniel}
    \affiliation{NK Labs, LLC, Cambridge, MA 02139, USA}
\author{M.~Russell}
    \affiliation{Acceleron Fusion, Inc., Cambridge, MA 02139, USA}
\author{G.~Gillig}
    \affiliation{Acceleron Fusion, Inc., Cambridge, MA 02139, USA}
\author{W.~R.~Cutler}
    \affiliation{Acceleron Fusion, Inc., Cambridge, MA 02139, USA}
    \affiliation{University of Oxford, Oxford OX1 2JD, United Kingdom}
\author{R.~Chaney}
    \affiliation{NK Labs, LLC, Cambridge, MA 02139, USA}
\author{S.~J.~Novario}
    \affiliation{Acceleron Fusion, Inc., Cambridge, MA 02139, USA}
\author{D.~M.~Harrington}
    \affiliation{Acceleron Fusion, Inc., Cambridge, MA 02139, USA}
    \affiliation{NK Labs, LLC, Cambridge, MA 02139, USA}
\author{A.~Golossanov}
    \affiliation{Acceleron Fusion, Inc., Cambridge, MA 02139, USA}
    \affiliation{Laboratory for Particle Physics, Paul Scherrer Institute, 5232 Villigen, Switzerland}
\author{W.~Stadolnik}
    \affiliation{NK Labs, LLC, Cambridge, MA 02139, USA}
    \affiliation{Northeastern University, Boston, MA 02115, USA}
\author{I.~D.~Spool}
    \affiliation{NK Labs, LLC, Cambridge, MA 02139, USA}
\author{K.~Kem}
    \affiliation{NK Labs, LLC, Cambridge, MA 02139, USA}
\author{J.~Simon}
    \affiliation{NK Labs, LLC, Cambridge, MA 02139, USA}
\author{A.~Gami}
    \affiliation{Acceleron Fusion, Inc., Cambridge, MA 02139, USA}
    \affiliation{NK Labs, LLC, Cambridge, MA 02139, USA}
    \affiliation{Northeastern University, Boston, MA 02115, USA}
\author{J.~A.~Allen}
    \affiliation{NK Labs, LLC, Cambridge, MA 02139, USA}
\author{J.~Betances}
    \affiliation{NK Labs, LLC, Cambridge, MA 02139, USA}
    \affiliation{Massachusetts Institute of Technology, Cambridge, MA 02139, USA}
\author{N.~J.~Brennan}
    \affiliation{NK Labs, LLC, Cambridge, MA 02139, USA}
\author{S.~Bull}
    \affiliation{Acceleron Fusion, Inc., Cambridge, MA 02139, USA}
\author{C.~Fagan}
    \affiliation{Torion USA, Inc., Henrietta, NY 14467, USA}
\author{P.~Gandhi}
    \affiliation{Fermi National Accelerator Laboratory, Batavia, IL 60510, USA}
\author{E.~Garcia Badaracco}
    \affiliation{Fermi National Accelerator Laboratory, Batavia, IL 60510, USA}
    \affiliation{University of California, Berkeley, Berkeley, CA 94720, USA}
\author{G.~Harris}
    \affiliation{Acceleron Fusion, Inc., Cambridge, MA 02139, USA}
\author{J.~T.~Hinchen}
    \affiliation{NK Labs, LLC, Cambridge, MA 02139, USA}
\author{O.~Eizenberg}
    \affiliation{The Helen Diller Quantum Center, Technion—Israel Institute of Technology, Haifa 3200003, Israel}\author{C. Johnstone}
    \affiliation{Fermi National Accelerator Laboratory, Batavia, IL 60510, USA}
\author{J.~D.~Kalow}
    \affiliation{Acceleron Fusion, Inc., Cambridge, MA 02139, USA}
    \affiliation{NK Labs, LLC, Cambridge, MA 02139, USA}
\author{M.~Kiburg}
    \affiliation{Fermi National Accelerator Laboratory, Batavia, IL 60510, USA}
    \affiliation{North Central College, Naperville, IL 60540, USA}
\author{I.~Kiniti}
    \affiliation{NK Labs, LLC, Cambridge, MA 02139, USA}
    \affiliation{Massachusetts Institute of Technology, Cambridge, MA 02139, USA}
\author{L.~E.~Knaian}
    \affiliation{Acceleron Fusion, Inc., Cambridge, MA 02139, USA}
\author{M.~Koch}
    \affiliation{Torion USA, Inc., Henrietta, NY 14467, USA}
\author{K.~Lau}
    \affiliation{NK Labs, LLC, Cambridge, MA 02139, USA}
\author{S.~Machavarapu}
    \affiliation{NK Labs, LLC, Cambridge, MA 02139, USA}
    \affiliation{Northeastern University, Boston, MA 02115, USA}
\author{I.~Marotta}
    \affiliation{Acceleron Fusion, Inc., Cambridge, MA 02139, USA}
\author{K.~McCormack}
    \affiliation{Acceleron Fusion, Inc., Cambridge, MA 02139, USA}
\author{M.~Mundt}
    \affiliation{NK Labs, LLC, Cambridge, MA 02139, USA}
    \affiliation{Northeastern University, Boston, MA 02115, USA}
\author{E.~Niner}
    \affiliation{Fermi National Accelerator Laboratory, Batavia, IL 60510, USA}
\author{K.~Payne}
    \affiliation{NK Labs, LLC, Cambridge, MA 02139, USA}
\author{C.~C.~Petitjean}
    \affiliation{Laboratory for Particle Physics, Paul Scherrer Institute, 5232 Villigen, Switzerland}
\author{A.~Sampat}
    \affiliation{NK Labs, LLC, Cambridge, MA 02139, USA}
\author{C.~R.~Shmayda}
    \affiliation{Torion Plasma Corp., Barrie, ON L4N 9A2, Canada}
\author{A.~Tejeda}
    \affiliation{NK Labs, LLC, Cambridge, MA 02139, USA}
    \affiliation{Massachusetts Institute of Technology, Cambridge, MA 02139, USA}
\author{D.~Zajac}
    \affiliation{NK Labs, LLC, Cambridge, MA 02139, USA}
    \affiliation{Northeastern University, Boston, MA 02115, USA}
\author{B.~Ohayon}
    \affiliation{The Helen Diller Quantum Center, Technion—Israel Institute of Technology, Haifa 3200003, Israel}
\author{J.~R.~Davies}
    \affiliation{Laboratory for Laser Energetics, University of Rochester, Rochester, NY 14627, USA}
\author{K.~R.~Lynch}
    \affiliation{Fermi National Accelerator Laboratory, Batavia, IL 60510, USA}
    \affiliation{York College, City University of New York, Jamaica, NY 11451, USA}
\author{W.~T.~Shmayda}
    \affiliation{Tritium Solutions, Inc., Henrietta, NY 14467, USA}
\author{A.~Antognini}
    \affiliation{Laboratory for Particle Physics, Paul Scherrer Institute, 5232 Villigen, Switzerland}
    \affiliation{Institute for Particle Physics and Astrophysics, ETH Zurich, 8093 Zurich, Switzerland}
\author{S.~O.~Newburg}
    \affiliation{Acceleron Fusion, Inc., Cambridge, MA 02139, USA}
    \affiliation{NK Labs, LLC, Cambridge, MA 02139, USA}
\author{A.~N.~Knaian}
    \affiliation{Acceleron Fusion, Inc., Cambridge, MA 02139, USA}
    \affiliation{NK Labs, LLC, Cambridge, MA 02139, USA}
    
    \else

    
    \author[1]{D.~Mayer}[orcid=0000-0001-6149-4196]
    \cormark[1]
    \ead{dmayer@acceleron.energy}
    \credit{Conceptualization, Methodology, Software, Validation, Formal analysis, Investigation, Resources, Data curation, Writing - Original Draft, Writing - Review and Editing, Visualization}

    \author[1]{H.P.~Binney}[orcid=0000-0001-6740-1966]
    \credit{Conceptualization, Methodology, Software, Validation, Formal analysis, Data curation, Writing - Original Draft, Writing - Review and Editing, Visualization}

    \author[1,2]{S.~Varner}[orcid=0009-0004-1234-5994]
    \credit{Conceptualization, Methodology, Software, Investigation, Resources, Writing - Original Draft, Writing - Review and Editing, Visualization}
    
    \author[1,2,3]{M.~Khandaker}
    \credit{Conceptualization, Methodology, Software, Investigation, Resources, Writing - Original Draft, Validation, Visualization}
    
    \author[1]{E.~Koukina}[orcid=0009-0009-1552-154X]
    \credit{Conceptualization, Methodology, Software, Investigation, Resources, Validation, Funding Acquisition, Writing - Original Draft}

    \author[2]{P.C.~McDaniel}[orcid=0000-0001-8147-5021]
    \credit{Conceptualization, Software, Methodology, Investigation, Resources}

    \author[1]{M.~Russell}[orcid=0000-0002-5545-0928]
    \credit{Methodology, Software, Formal analysis, Data curation, Writing - Review and Editing}
    
    \author[1]{G.~Gillig}
    \credit{Software, Formal analysis, Methodology, Visualization,  Writing - Original Draft}
    
    \author[1,4]{W.R.~Cutler}[orcid=0009-0003-4900-0853]
    \credit{Software, Data Curation, Methodology, Formal analysis, Investigation, Resources}
    
    \author[2]{R.~Chaney}
    \credit{Conceptualization, Methodology, Investigation, Resources}
    
    \author[1]{S.J.~Novario}[orcid=0000-0001-7836-1269]
    \credit{Software, Formal analysis, Methodology, Writing - Review and Editing}

    \author[1,2]{D.M.~Harrington}[orcid=0009-0002-1944-1810]
    \credit{Conceptualization, Methodology, Investigation, Resources, Software}
    
    \author[1, 5]{A.~Golossanov}[orcid=0000-0002-7044-5211]
    \credit{Conceptualization, Methodology, Investigation, Resources, Supervision, Project administration}
    
    \author[2, 3]{W.~Stadolnik}
    \credit{Methodology, Investigation, Resources}
    
    \author[2]{I.D.~Spool}
    \credit{Methodology, Investigation, Resources}

    \author[2]{K.~Kem}
    \credit{Methodology, Investigation, Resources}
    
    \author[2]{J.~Simon}[orcid=0009-0000-2375-3396]
    \credit{Methodology, Investigation, Resources}
    
    \author[1,2,3]{A.~Gami}[orcid=0009-0003-6177-9222]
    \credit{Methodology, Investigation, Resources}

    \author[2]{J.A.~Allen}
    \credit{Methodology, Software}

    \author[2,6]{J.~Betances}
    \credit{Methodology, Investigation, Resources}

    \author[2]{N.J.~Brennan}[orcid=0009-0000-9003-1481]
    \credit{Methodology, Investigation, Resources}

    \author[1]{S.~Bull}
    \credit{Methodology, Investigation, Resources}

    \author[7]{C.~Fagan}[orcid=0000-0002-8438-6208]
    \credit{Investigation, Resources, Supervision, Project Administration}

    \author[9]{P.~Gandhi}[orcid=0000-0002-2831-8614]
    \credit{Methodology, Investigation, Resources}

    \author[9, 10]{E.~Garcia~Badaracco}[orcid=0000-0003-0860-766X]
    \credit{Methodology, Investigation, Resources}

    \author[1]{G.~Harris}[orcid=0009-0005-3046-4441]
    \credit{Methodology, Investigation, Resources}

    \author[2]{J.T.~Hinchen}
    \credit{Methodology, Investigation, Resources}
    
    \author[11]{O.~Eizenberg}[orcid=0009-0000-0489-1582]
    \credit{Formal Analysis, Methodology, Investigation, Software}
    
    \author[9]{C.~Johnstone}[orcid=0000-0002-0380-6216]
    \credit{Conceptualization, Investigation, Methodology, Validation, Supervision, Resources, Project Administration, Funding Acquisition}

    \author[1,2]{J.D.~Kalow}[orcid=0009-0003-9375-0045]
    \credit{Methodology, Investigation, Resources}
    
    \author[9, 12]{M.~Kiburg}[orcid=0000-0002-9774-537X]
    \credit{Conceptualization, Investigation, Methodology, Validation, Supervision, Resources, Project Administration}

    \author[2,6]{I.~Kiniti}
    \credit{Methodology, Investigation, Software, Resources}
    
    \author[1]{L.E.~Knaian}
    \credit{Methodology, Investigation, Resources}
     
    \author[7]{M.~Koch}[orcid=0009-0002-3839-2401]
    \credit{Methodology, Investigation, Resources}
    
    \author[2]{K.~Lau}
    \credit{Methodology, Investigation, Software}
    
    \author[2,3]{S.~Machavarapu}[orcid=0009-0003-8945-3240]
    \credit{Methodology, Investigation, Resources}
    
    \author[1]{I.~Marotta}
    \credit{Methodology, Investigation, Resources}
    
    \author[1]{K.~McCormack}[orcid=0000-0003-3684-7169]
    \credit{Methodology, Investigation, Resources}
    
    \author[2,3]{M.~Mundt}[orcid=0009-0007-1191-4632]
    \credit{Methodology, Investigation, Software, Resources}
    
    \author[9]{E.~Niner}[orcid=0000-0003-4302-4937]
    \credit{Conceptualization, Methodology, Resources}
    
    \author[2]{K.~Payne}[orcid=0009-0000-7962-2774]
    \credit{Methodology, Investigation, Software}
    
    \author[5]{C.C.~Petitjean}
    \credit{Conceptualization, Formal Analysis, Investigation, Methodology, Validation, Resources}
    
    \author[2]{A.~Sampat}
    \credit{Methodology, Investigation, Software}
    
    \author[13]{C.R.~Shmayda}[orcid=0009-0007-0761-168X]
    \credit{Methodology, Investigation, Software, Resources, Supervision}
    
    \author[2,6]{A.~Tejeda}
    \credit{Methodology, Investigation, Resources}
    
    \author[2,3]{D.~Zajac}[orcid=0009-0009-1832-9000]
    \credit{Methodology, Investigation, Software}

    \author[11]{B.~Ohayon}[orcid=0000-0003-0045-5534]
    \credit{Resources, Supervision, Funding Acquisition}
    
    \author[8]{J.R.~Davies}[orcid=0000-0001-8233-8272]
    \credit{Conceptualization, Supervision, Funding Acquisition, Resources, Project Administration}
    
    \author[9,14]{K.R.~Lynch}[orcid=0000-0002-8007-1196]
    \credit{Conceptualization, Methodology,  Supervision, Funding Acquisition, Resources, Project Administration}

    \author[15]{W.T.~Shmayda}[orcid=0000-0003-2949-0341]
    \credit{Conceptualization, Methodology, Investigation,  Supervision, Funding Acquisition, Resources, Project Administration}
    
    \author[5,16]{A.~Antognini}[orcid=0000-0002-1837-0419]
    \credit{Conceptualization, Formal Analysis, Investigation, Methodology, Validation, Supervision, Funding Acquisition, Resources, Project Administration}
    
    \author[1,2]{S.O.~Newburg}[orcid=0009-0005-5366-7153]
    \credit{Conceptualization, Investigation, Methodology, Supervision, Funding Acquisition, Resources, Project Administration}
            
    \author[1,2]{A.N.~Knaian}[orcid=0000-0001-7336-6503]
    \credit{Conceptualization, Methodology, Software, Validation, Formal analysis, Investigation, Data curation, Writing - Review and Editing, Supervision, Funding Acquisition, Resources, Project Administration}

    \affiliation[1]{organization={Acceleron Fusion, Inc.},
                city={Cambridge},
                state={MA},
                postcode={02139}, 
                country={USA}}
    \affiliation[2]{organization={NK Labs, LLC},
                city={Cambridge},
                state={MA},
                postcode={02139}, 
                country={USA}}
    \affiliation[3]{organization={Northeastern University},
                city={Boston},
                state={MA},
                postcode={02115}, 
                country={USA}}
    \affiliation[4]{organization={University of Oxford},
                city={Oxford},
                postcode={OX1 2JD}, 
                country={United Kingdom}}
    \affiliation[5]{organization={Laboratory for Particle Physics, Paul Scherrer Institute},
                city={5232 Villigen},
                country={Switzerland}}
    \affiliation[6]{organization={Massachusetts Institute of Technology},
                city={Cambridge},
                state={MA},
                postcode={02139},
                country={USA}}
    \affiliation[7]{organization={Torion USA, Inc.},
                city={Henrietta},
                state={NY},
                postcode={14467},
                country={USA}}
    \affiliation[8]{organization={Laboratory for Laser Energetics, University of Rochester},
                city={Rochester},
                state={NY},
                postcode={14627},
                country={USA}}
    \affiliation[9]{organization={Fermi National Accelerator Laboratory},
                city={Batavia},
                state={IL},
                postcode={60510},
                country={USA}}
    \affiliation[10]{organization={University of California, Berkeley},
                city={Berkeley},
                state={CA},
                postcode={94720},
                country={USA}}
    \affiliation[11]{organization={The Helen Diller Quantum Center, Technion—Israel Institute of Technology},
                city={Haifa 3200003},
                country={Israel}}
    \affiliation[12]{organization={North Central College},
                city={Naperville},
                state={IL},
                postcode={60540},
                country={USA}}
    \affiliation[13]{organization={Torion Plasma Corp.},
                city={Barrie},
                state={ON},
                postcode={L4N 9A2},
                country={Canada}}
    \affiliation[14]{organization={York College, City University of New York},
                city={Jamaica},
                state={NY},
                postcode={11451},
                country={USA}}
    \affiliation[15]{organization={Tritium Solutions, Inc.},
                city={Henrietta},
                state={NY},
                postcode={14467},
                country={USA}}
    \affiliation[16]{organization={Institute for Particle Physics and Astrophysics, ETH Zurich},
                city={8093 Zurich},
                country={Switzerland}}

\fi

\begin{abstract}
The Muon-catalyzed Fusion (\textmu CF) Experiment (MuFusE) aims to measure 
\textmu CF in mixtures of deuterium and tritium across a wide range of pressures and
temperatures in a large-volume diamond anvil cell.  Pressures up to 933\,MPa and temperatures between 20--400\,K have been achieved so far, substantially surpassing pressures and temperatures previously achieved in static deuterium-tritium targets.  The detectors surrounding the diamond anvil cell must tag incoming muons and outgoing muon-decay electrons and measure 2.45 and 14.1 MeV neutrons emitted in deuterium-deuterium and deuterium-tritium fusion, respectively.  We present the design and commissioning of a full detector suite to measure a \textmu CF reaction. An ultra-thin plastic scintillator entry muon detector and a thin double-panel upstream veto, both with silicon photomultiplier readout, detect incoming muons. Eight double-panel plastic scintillator detectors measure muon-decay electrons, and a segmented array of 25 EJ-309 liquid scintillator neutron detectors provide 68\% and 72\% solid-angle coverage, respectively. The data acquisition system fully digitizes neutron detector waveforms at 500\,MS/s with 14-bit resolution, allowing the pulse pileup characteristic of \textmu CF events to be resolved. The detectors were commissioned during the MuFusE 2025 beam campaign at the Paul Scherrer Institute \textpi E1 beamline with a 46\,MeV/$c$ muon beam. Calibration with $^{137}$Cs, $^{54}$Mn, $^{60}$Co and AmBe sources, matched to Geant4 simulations, yields an array-mean energy resolution of $2.9 \pm 0.2$\% at 4.44\,MeV. The entry detector tags muons with $95.0^{+0.8}_{-0.9}$\% efficiency, and the detectors are time-aligned with Gaussian widths of 2--10\,ns. The integrated detector system successfully recorded complete \textmu CF events, observing clear signals of both deuterium-deuterium and deuterium-tritium fusion above the background.
\end{abstract}

\begin{highlights}
\item DT and DD muon-catalyzed fusion measured in a diamond anvil cell 
\item Modern readout electronics digitized full detector waveforms at 500 MS/s
\item Neutron detectors provided high geometric coverage around interaction point
\item All detector systems integrated and characterized during 2025 beam campaign
\end{highlights}


\maketitle
\acrodef{CAD}{computer-aided design}
\acrodef{MC}{Monte Carlo}

\acrodef{DD}{deuterium-deuterium}
\acrodef{DT}{deuterium-tritium}

\acrodef{DAC}{diamond anvil cell}

\acrodef{EMD}{Entry Muon Detector}
\acrodef{RVMD}{Reverse Veto Muon Detector}

\acrodef{ND}{Neutron Detector}
\acrodef{ED}{Electron Detector}

\acrodef{SiPM}{silicon photomultiplier}
\acrodef{PMT}{photomultiplier tube}
\acrodef{TIA}{transimpedance amplifier}
\acrodef{PSD}{pulse shape discrimination}
\acrodef{DAQ}{data acquisition}
\acrodef{PCB}{printed circuit board}
\acrodef{ADC}{analog-to-digital converter}
\acrodef{PSI}{Paul Scherrer Institute}
\acrodef{HIPA}{High Intensity Proton Accelerator}


\section{Introduction}\label{sec:intro}

When deuterium and tritium nuclei fuse, they produce an alpha particle and a neutron carrying 14 MeV of kinetic energy.  Controlling the \acf{DT} fusion process is seen as a path to large-scale production of low-cost, clean energy.  Two prominent approaches to overcoming the Coulomb repulsion between nuclei, inertial confinement (ICF) and magnetic confinement (MCF), both require reliable creation and manipulation of extremely hot plasmas. Muon-catalyzed fusion (\textmu CF) is an alternative approach that proceeds efficiently even at room temperature.  In \textmu CF, a negative muon replaces one of the electrons binding a hydrogen molecule, forming an exotic muonic hydrogen molecule.  As the muon is about 200 times heavier than the electron, the internuclear distance of the muonic molecule is reduced by approximately the same factor \cite{petitjean_progress_1992, froelich_muon_1992, Breunlich1989, jones_muon-catalysed_1986}. At such small distances, the nuclei in a muonic molecule tunnel through the Coulomb barrier and fuse within picoseconds. Because it is not consumed in the nuclear process, the muon is merely a catalyst and can participate in many fusion events before it decays.

Three factors determine how many fusion events a single muon can catalyze.  First, the muon has a mean lifetime at rest of $\tau_0=2.2 $ \textmu s.  Second, the muon-catalyzed fusion cycling rate, $\Lambda_c$, sets the average time between fusion events and is dominated by density-dependent muonic molecular formation rates of order $\sim10^8$ s$^{-1}$~\cite{froelich_muon_1992, Breunlich1989}. Third, there is a small probability in each fusion cycle that the muon will be captured by the outgoing alpha particle, referred to as alpha sticking \cite{jackson_catalysis_1957}.  Some portion of the time, interactions with surrounding material free, or reactivate, the stuck muon.  The effective sticking probability, $\omega_s$, is defined as the probability that the muon will remain stuck to the alpha particle, preventing it from catalyzing additional reactions.  The muon lifetime and $\omega_s$ place an upper limit on the average number of fusion reactions, $Y$, a muon can catalyze, given the length of a fusion cycle:
\begin{equation}
    Y = \left( \omega_s + \tfrac{1}{\tau_0 \Lambda_c} \right) ^{-1}.
\end{equation}

Since the \textmu CF process does not require the extreme conditions required for MCF or ICF, it could be promising for energy production if the number of fusions per muon can be increased and the energy cost to produce a muon can be decreased compared to historical benchmarks \cite{spencer_kelly_investigation_2021, ponomarev_muon_1990, eliezer_muon-catalyzed_1994}.  \textmu CF has been measured under various experimental conditions, with over 100 fusions per muon achieved in some experiments \cite{jones_observation_1986,bruenlich-PhysRevLett.58.329, Petitjean2001}.  Notably, several measurements
of $\omega_s$ disagree with theoretical predictions at high hydrogen densities \cite{jones_observation_1986, bruenlich-PhysRevLett.58.329, rafelski_muon_1989}.  A longstanding goal in the field has been to measure \textmu CF at much higher densities and temperatures, in order to shed light on these discrepancies and determine whether the fusion yield, $Y$, can be improved.  Further, since the original experimental programs concluded, developments outside the field have renewed interest in optimizing \textmu CF for energy production.  These developments include more efficient superconducting radio-frequency (SRF) accelerators \cite{Padamsee_2017}, ionization cooling of muon beams \cite{MICE2024}, high-strength materials that tolerate elevated temperatures, and expanded computing capacity. This motivates higher-accuracy measurements that can resolve these discrepancies and extend to higher densities and temperatures than previously explored.

The Muon-catalyzed Fusion Experiment (MuFusE) aims to measure \textmu CF across a wide range of temperatures and pressures by using a \ac{DAC}, which can hold a sample of \ac{DD} or \ac{DT} \cite{koukina_design_2026} at pressures up to 933 MPa and temperatures up to 400 K \cite{kalow2026mufuselargevolumediamondanvil}.  The ultimate goal of the experiment is to measure the total neutron yield, $Y$, effective sticking probability, $\omega_s$, and cycling rate, $\Lambda_c$, of \ac{DT} fusion in areas of parameter space that have not been previously explored by other experiments.  Measuring \ac{DD} fusion, which can produce a 2.45 MeV neutron and $^3$He, is also of interest both because of the rich physics of the \ac{DD} fusion cycle \cite{Petitjean2001, toyama26, Balin2011, Yamashita2022} and as a contributor to the overall \ac{DT} fusion process.  \ac{DD} fusion has a much lower cycling rate than \ac{DT} fusion, making both the signal-to-noise ratio and the pileup lower.  The goal of measuring both types of fusion imposes unique requirements on the detector systems for the experiment.

Figure \ref{fig:fullsystem} shows a \acf{CAD} model of the experiment.  The \ac{DAC} is cryogenically loaded with liquid \ac{DD} or \ac{DT} and is contained within a vacuum chamber with a mylar beam entrance window.  Supporting gas-handling and cryogenic infrastructure is located above the detector systems.  Surrounding the \ac{DAC} is a full suite of detectors to measure the neutrons and decay electrons emitted by the \textmu CF cycle. The detector suite must provide a tag for the incoming muon, high geometric coverage for neutrons and decay electrons, and time synchronization between detector systems so that full \textmu CF events can be constructed and analyzed. In addition, the neutron detectors must measure the high-energy fusion neutrons which are produced by the fusion reaction, providing accurate energy calibration and sufficient \ac{PSD} to discriminate between nuclear-recoil interactions (from neutrons) and electron recoils (from electrons and gamma rays).

We present the design of the MuFusE detector and \ac{DAQ} system, along with commissioning and characterization data from our 2025 beam campaign.  With this system, we successfully observed evidence of \ac{DD} and \ac{DT} muon-catalyzed fusion above the background, enabling study of the \textmu CF process at novel temperatures and pressures.

\section{Experimental Design}\label{sec:expIntro}

The goal of the MuFusE detectors is to measure the decay electron and fusion neutrons emitted from \ac{DD} or \ac{DT} fusion occurring in a \acf{DAC}.  Within the \ac{DAC}, the \ac{DD} or \ac{DT} mixture is compressed to extreme densities with 5 mm diameter diamond anvils.  The \ac{DAC} system also cools and heats the sample to temperatures between 20 K and 400 K \cite{kalow2026mufuselargevolumediamondanvil, koukina_design_2026}.  The \ac{DAC} holds a relatively small sample volume of $\approx$19 mm$^3$ compared to previous \textmu CF experiments, meaning that most muons from the beam will not stop in the cell.  Further, the large amount of material required to hold high pressures means that secondary particle interactions may occur.  This imposes several requirements on the detector system.  Especially for \ac{DD} fusion, the detectors must have the ability to detect when a muon enters the cell and reject off-axis muons which will create background from muon-capture or decay elsewhere in the experiment.  Additionally, high geometric coverage around the interaction point is necessary to detect rare \ac{DD} fusion neutrons.  The detectors must also accommodate the \ac{DAC} and gas handling infrastructure while remaining sufficiently far from heating elements.  For \ac{DT} fusion, the high cycling rate and relatively large detectors create extensive pileup, requiring full waveform digitization rather than hit-based data acquisition in order to accurately measure the deposited energy.

\begin{figure*}
    \centering
    \includegraphics[width=\linewidth]{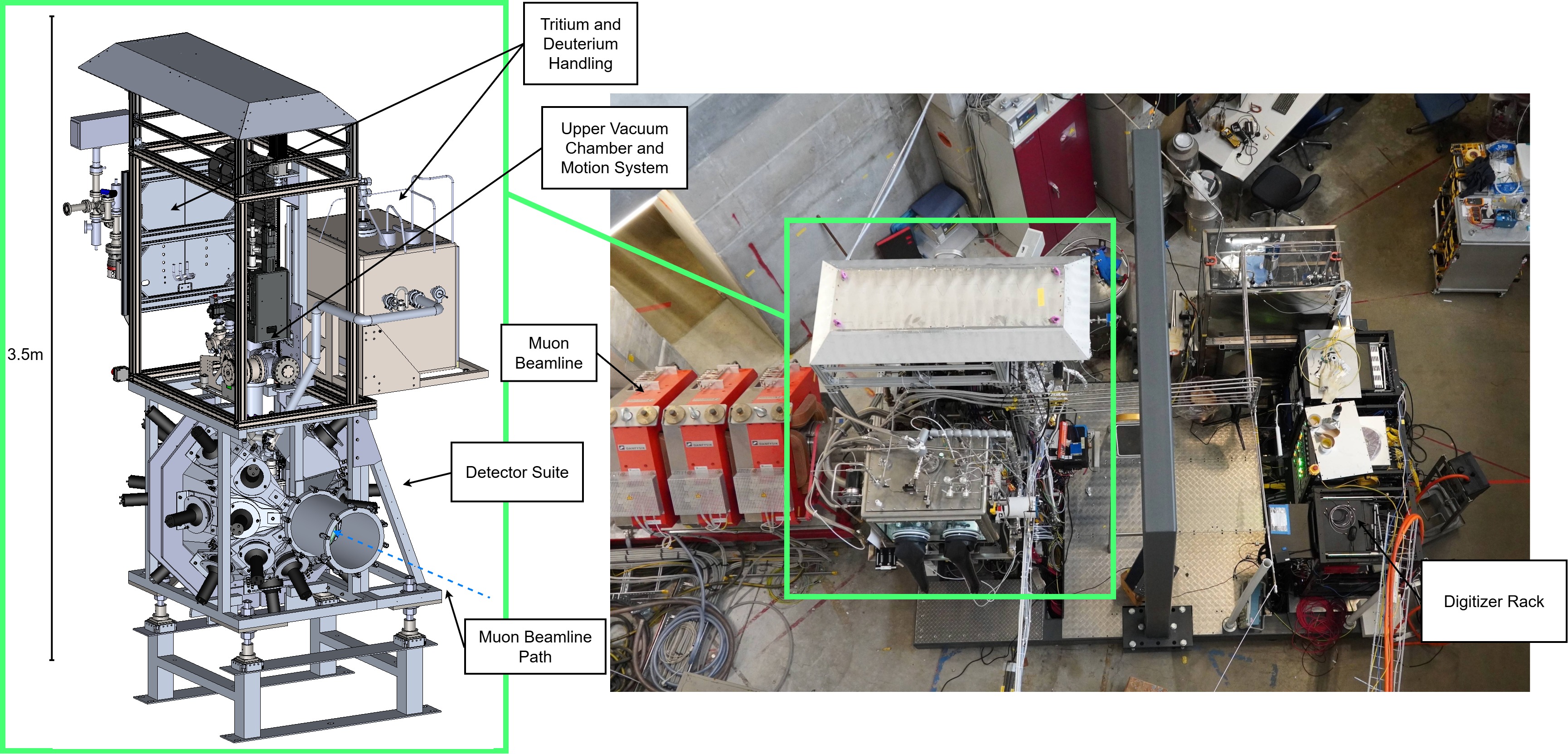}
    \caption{Full experiment \acf{CAD} model highlighting the beamline path and location of the detector suite, and the experiment installed at the \textpi{}E1 muon beamline at the Paul Scherrer Institute in 2025.}
    \label{fig:fullsystem}
\end{figure*}

\begin{figure*}
    \centering
    \includegraphics[width=1\linewidth]{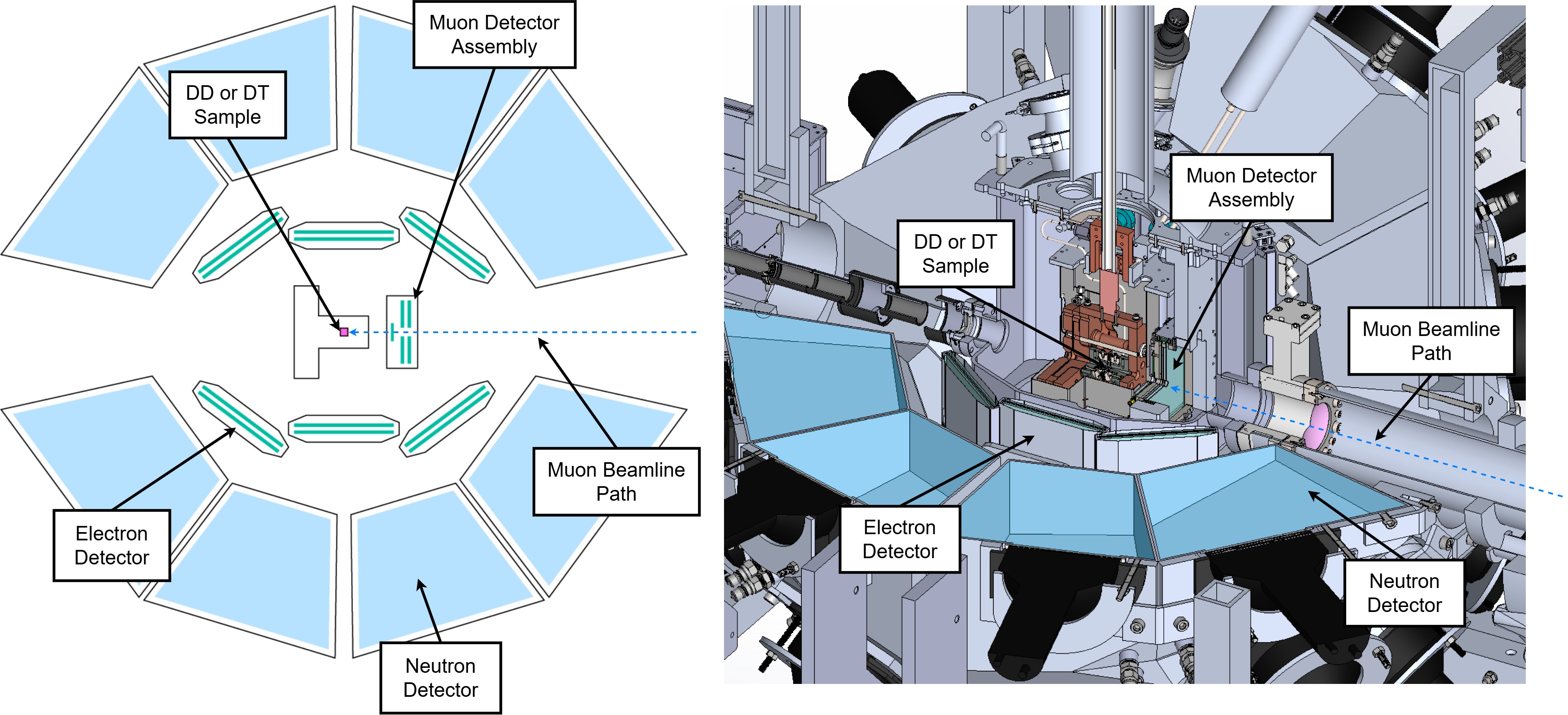}
    \caption{Left: schematic of MuFusE detector systems.  The beam passes through the muon detector assembly into the \ac{DAC}.  Fusion neutrons are registered in surrounding \acp{ND}, and decay electrons are registered in \acp{ED}.  Right: Section view of the experiment.}
    \label{fig:secView}
\end{figure*}

The experimental apparatus is placed in front of the \textpi{}E1 beamline at the \acf{PSI} in Villigen, Switzerland.  Figure \ref{fig:fullsystem} shows the entire experimental setup installed at the \textpi{}E1 beamline, with the location of the detector suite highlighted.  The muons pass through the diamond windows of the \ac{DAC} and stop in the \ac{DD} or \ac{DT} sample.  The beam was tuned to 46 MeV/c to optimize muon stopping within the sample volume.  Figure \ref{fig:secView} shows a section view of the detector layout surrounding the vacuum chamber and \ac{DAC}.  The muon beam enters the experiment and either impacts the \acf{EMD}, indicating it will likely intersect the cell, or the \acf{RVMD}, indicating it is off-axis and unlikely to be associated with a fusion event.  These detectors are essential for rejecting background for \ac{DD} fusion in particular, since the neutron yield for \ac{DD} fusion is only 1--3 neutrons on average.  
Both the \ac{EMD} and \ac{RVMD} consist of plastic scintillators instrumented by \acp{SiPM}, and they are packaged into one assembly due to volume and heat dissipation constraints.  

Fusion neutrons are detected in an array of \acp{ND} arranged in a ball surrounding the \ac{DAC}.  Each \ac{ND} consists of a liquid scintillator volume instrumented with a \ac{PMT}.  The liquid scintillator provides \acf{PSD}, allowing electron- and nuclear-recoil interactions to be distinguished and further reducing background. The 25 \acp{ND} provide 72\% geometric solid angle coverage, allowing for increased probability of detection of rare \ac{DD} fusion neutrons.  

When the muon decays, it will no longer be able to catalyze fusion.  Decay electrons are detected in a set of 8 \acp{ED}, which are positioned between the outer walls of the vacuum chamber and the inner walls of the \ac{ND} ball, providing 68\% geometric solid angle coverage.  Each \ac{ED} consists of two panels of plastic scintillator instrumented by \acp{SiPM}.  The double-panel design allows for background rejection, since electrons usually generate coincident hits in both panels.

The \acf{DAQ} system must record data from all detectors using the same clock and reduce the data rate to a manageable level.  Additionally, the MuFusE \ac{DAQ} system provides full waveform digitization of the \acp{ND}.  Past \textmu CF \ac{DT} experiments operated neutron detectors primarily in hit-based mode \cite{Jones1983, Breunlich1986}, with some performing limited waveform digitization \cite{bom_experimental_2005}.  Pulse pileup in the \acp{ND} will be high due to the high geometric coverage and larger detector volume of our system, the fast cycling rates observed in \ac{DT} fusion under high-density conditions, and the secondary particles produced by the interaction of neutrons with material surrounding the \ac{DAC}.  The experiment uses modern readout electronics to digitize full \ac{ND} waveforms at 500 MS/s with 14-bit resolution, providing new insight into \textmu CF dynamics compared to  historical experiments.  Together, the detector and \ac{DAQ} systems can accurately measure both \ac{DD} and \ac{DT} fusion reactions.

\section{Monte Carlo Simulations}
In order to design the detectors and analyze their performance, we used a custom program that allowed full \ac{CAD} models of the detector array to be exported into Geant4 (version 10.7.1) \cite{geant4_2003, geant4_2006, geant4_2016}.  Particle transport in the experiment and interactions in the detectors could then be modeled with high fidelity.  These simulations were used extensively in the design of the detector system, allowing for fast iteration.  They were also used to analyze and interpret calibration data, as described further in Section~\ref{sec:calib}.

 The simulation recorded energy depositions, times, and recoil-species for interactions within the detectors' active volumes and could optionally include optical photon simulations of the scintillator and detector response, which were used to inform the readout and mechanical design of the detectors. The \texttt{ENDF-B-VIII.1} library was used for high-precision neutron transport simulations.  Neutron interactions within the scintillator exhibit a quenched light-yield, as recoil protons produce less light (and thus reconstruct at a considerably lower energy) than an equivalent-energy electron interaction. We discuss our treatment of this nuclear recoil quenching further in Section~\ref{sec:calib}. In the case of multiple nuclear-recoil scatters occurring within one detector in simulation, the energy of each recoil was quenched separately and then summed into a total energy. Hit-based detector simulations (i.e. without optical photon simulation) were used throughout this work to generate \ac{MC} spectra of various detector interactions, which are used to interpret and calibrate our observed detector responses.

\section{Detector Suite}\label{sec:detectorSuite}

\subsection{Muon Detectors}

\begin{figure*}
    \centering
    \includegraphics[width=\linewidth]{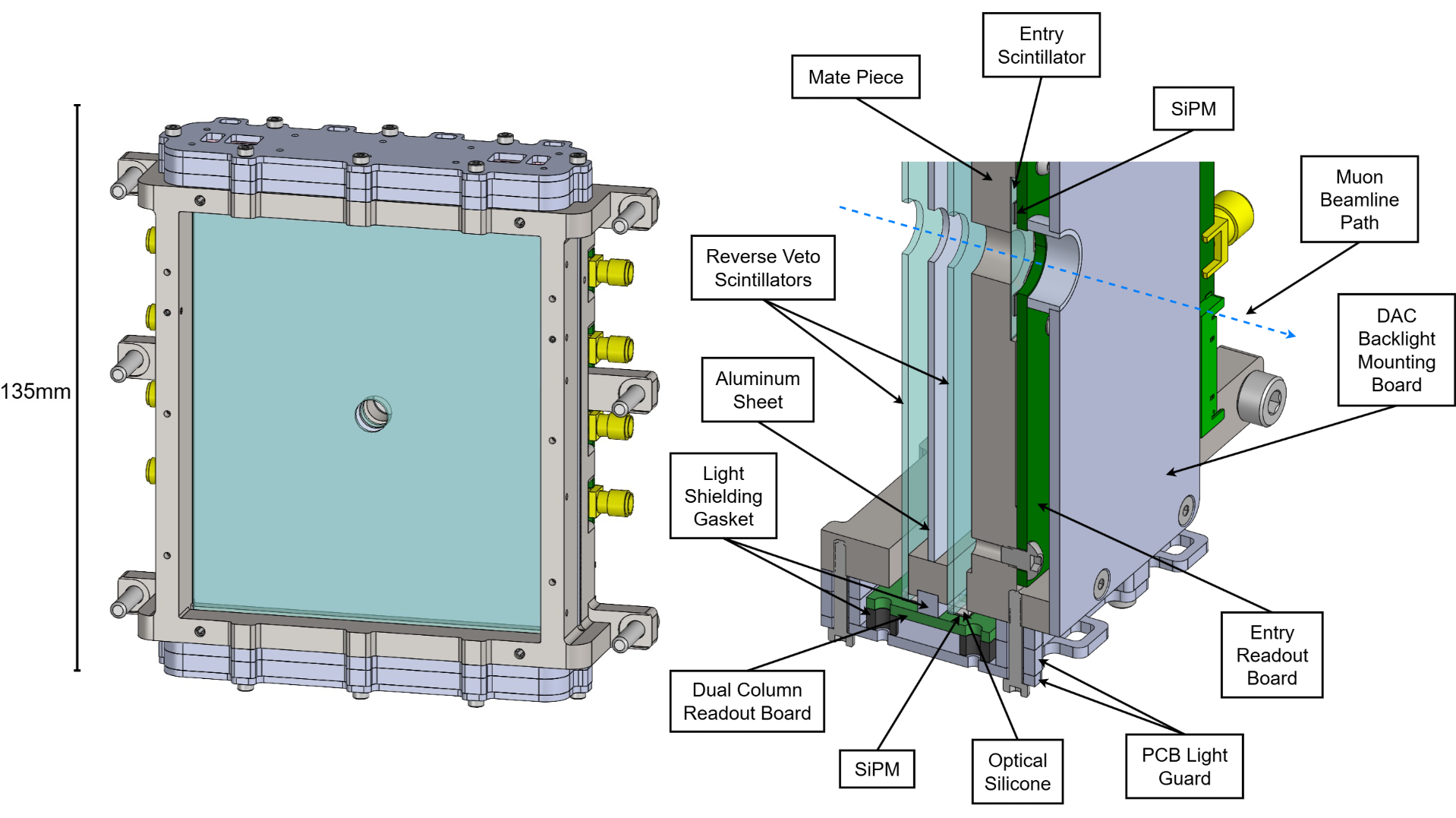}
    \caption{Left: CAD model of muon detector assembly with height for scale. Right: Entry and reverse muon detector assembly section view, showing key components and design features.}
    \label{fig:muonDetectorCAD}
\end{figure*}

The muon detector assembly consists of the \acf{EMD} and \acf{RVMD}, with the \ac{RVMD} upstream of the \ac{EMD}. The section view of the assembly is shown in Figure~\ref{fig:muonDetectorCAD}, and its placement within the MuFusE experiment is shown in Figure~\ref{fig:secView}. Since the hydrogen isotope mixture sample is significantly smaller in diameter than the muon beam, approximately 1\% of incident muons intersect the sample. The \ac{RVMD} consists of two plastic scintillators with holes through their centers, concentric to the beamline, to detect muons that are unlikely to stop in the sample. \ac{RVMD} hits indicate that coincident particle detections in  other detectors are likely not associated with fusion. The \ac{EMD} counts muons that can stop in the sample and catalyze fusion and is positioned immediately downstream of the \ac{RVMD}, with its scintillator's downstream side 63.4 mm from the center of the sample. 

Due to its close proximity to the \ac{DAC}, the muon detector assembly must be able to sufficiently dissipate heat, both for protecting detector electronics during sample heating and minimizing thermal radiation from electronics during sample cooling. To achieve minimal thermal resistance between the detector components and the outside of the vacuum chamber, the \ac{RVMD} and \ac{EMD} are mounted to a shared, compact, stainless steel frame, referred to as the mate piece. Between the \ac{RVMD} and \ac{EMD}, the mate piece consists of a 6 mm thick segment of stainless steel with an 8 mm diameter hole through its center, along the beam axis, to allow on-axis muons to pass through while blocking off-course muons from stopping in electronics downstream of the \ac{RVMD}. Portions of the detector where the mate piece does not block out light are wrapped in thin, aluminum tape to prevent light-leak backgrounds. 

The \ac{EMD} features a 0.2 mm thick scintillator disc for detecting muons, which is made of EJ-214 by Eljen Technology. The thinnest scintillator capable of detecting muons, as determined by simulations, was chosen in order to reduce multiple-scattering and range-straggling of the muon beam before reaching the sample. The scintillator sits in a 1 mm deep recessed circle on the downstream side of the mate piece and is located concentrically with the opening in the mate piece using two stainless steel pins. 

\begin{figure*}
    \centering
    \includegraphics[width=\linewidth]{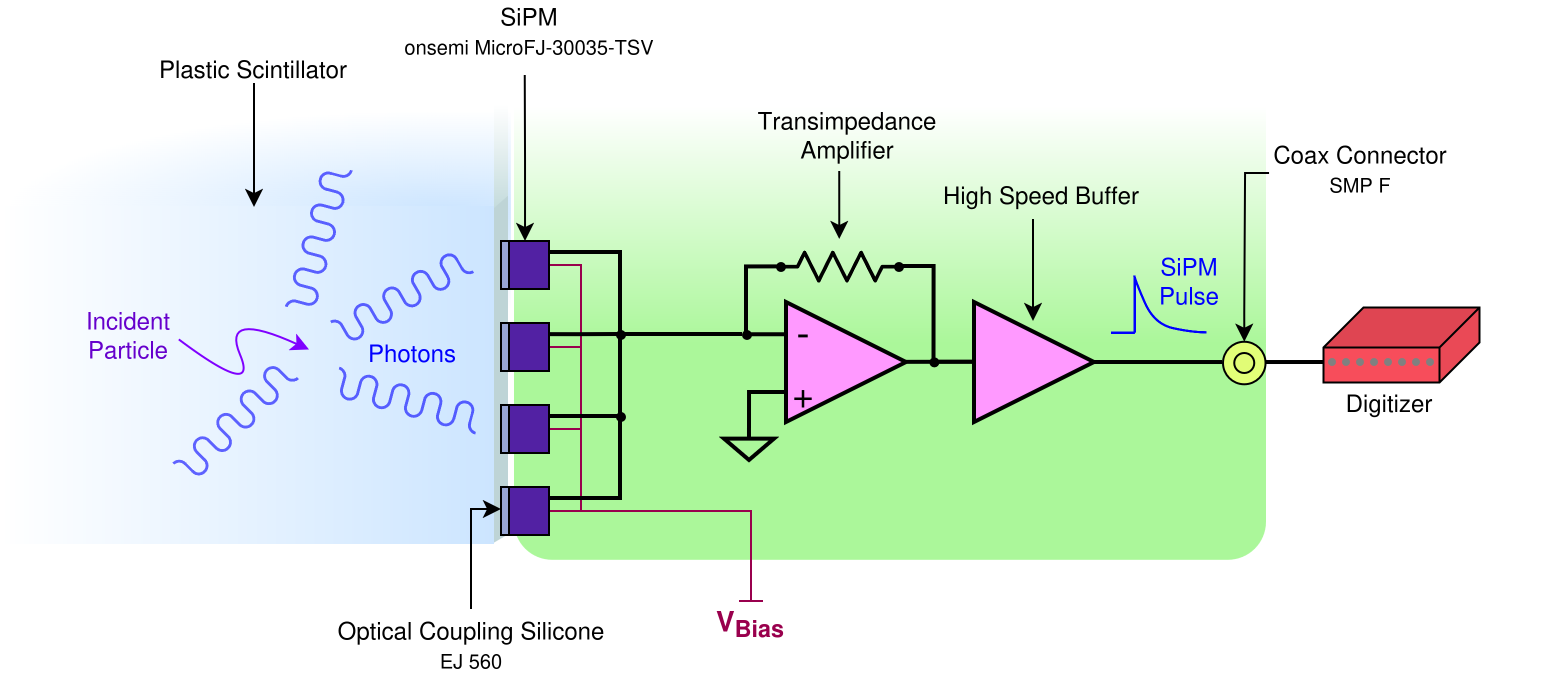}
    \caption{Block diagram of the SiPM signal chain for the muon and electron detector readout.}
    \label{fig:SiPMSignalChain}
\end{figure*}

Both the \ac{EMD} and the \ac{RVMD} scintillators are optically coupled to an array of Onsemi MicroFJ-30035-TSV SiPMs (3 $\times$ 3 mm$^2$ active area) mounted on a custom printed circuit board (PCB).  On all \ac{SiPM} readout boards in the detector suite, \ac{SiPM} photocurrent is processed by a \ac{TIA} \cite{onsemi_AND9782}, which converts it to an amplified signal, followed by a buffer stage that drives the output over coaxial cable to the digitizer inputs. A schematic of the detector readout signal chain is presented in Figure~\ref{fig:SiPMSignalChain}. During the beam campaign, all SiPMs were biased at an operating voltage of $-26.5$ V (nominally 1.8--2.3 V overvoltage at a temperature of 21$^\circ$C, according to the manufacturer~\cite{onsemi_microj}). The feedback network component values were calculated to ensure appropriate signal scaling and amplifier stability. This configuration ensured a fast and stable response while preventing amplifier oscillation. The circuit produced output pulses with $\sim$100--300 mV peak amplitudes for typical energy depositions of interest on each detector channel.

The \ac{EMD} scintillator has a 25 mm diameter, larger than the diameter of the mate piece hole, so that \ac{SiPM}s on the readout board can be positioned outside of the beam path. Signals are detected using the \ac{EMD} readout board, a 100 mm $\times$ 90 mm custom PCB with a circular array of 8 \acp{SiPM}.  The scintillator is both mechanically constrained and optically coupled to the readout board \acp{SiPM} by lightly-compressed, square pads of EJ-560 optical silicone from Eljen Technology. The readout board screws into the mate piece and clamps the silicone and scintillator in place.  A configurable resistor network allows adjacent SiPM cathodes to be summed in parallel, enabling flexible grouping into one to eight readout channels. During the 2025 beam campaign, the board was configured to have four active channels of two \ac{SiPM}s each. 

The \acf{RVMD} employs a double panel design with two parallel 88 mm $\times$ 115 mm $\times$ 1 mm EJ-200 plastic scintillator panels with 8 mm diameter holes through them. The two panels assist in distinguishing between hits from off-axis muons and hits from gammas and fusion neutrons. Each scintillator is held in place using 4 set screws, with circular, silicone pads on their ends, which push the scintillator against two strips of stainless steel on the mate piece. A 0.98 mm thick sheet of aluminum between the scintillators reduces backgrounds by both blocking optical crosstalk between the two scintillator layers and stopping recoil-protons originating in one scintillator from striking the other. 

The \ac{RVMD} is read out by dual-column readout boards, each of which carries 24 SiPMs in a double column array, with one column aligned with each scintillator panel of the detector.  The top and bottom edges of the scintillators extend outside of the mate piece, where the readout boards with optical silicone pads on each \ac{SiPM} are compressed against the edges of the scintillators. To prevent light within the vacuum chamber from leaking into the detector at power and signal cable inlets, all connectors are on the side of the PCB opposite the \acp{SiPM}, and a custom Viton flat gasket with cutouts for the connectors is compressed between the connector side of the PCB and an aluminum plate. Additional Viton gaskets are then used as walls between the aluminum plate and the mate piece to further prevent light leaks around the \acp{SiPM}.  The SiPM cathodes in each column are summed into a single readout channel, resulting in two channels per board. Each PCB is 19 mm $\times$ 92 mm.

\subsection{Electron Detectors}
\begin{figure*}
    \centering
    \includegraphics[width=\linewidth]{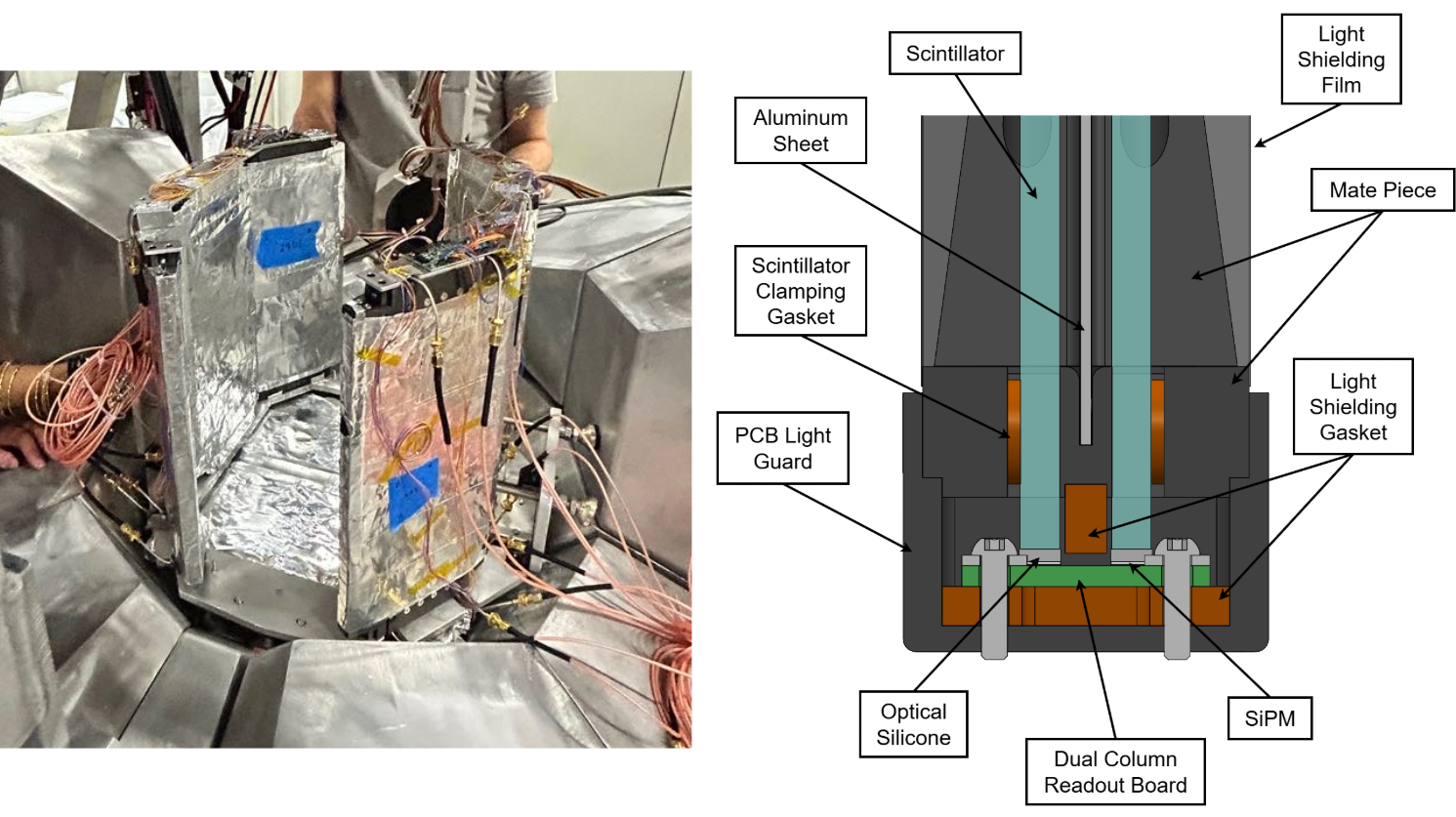}
    \caption{Left: electron detector assembly inside of neutron detector ball during installation. Right: Electron detector section view, showing key components and design features. }
    \label{fig:electronDetector}
\end{figure*}

The \acfp{ED} are designed to detect the electron emitted when a muon decays.  Each is composed of two scintillator panels.  Figure \ref{fig:electronDetector} (left) shows the ED assembly inside of the neutron detector ball, and Figure \ref{fig:electronDetector} (right) shows the section view of a single ED. 

The \acp{ED} are designed to be thin and tall to maximize coverage of the sample while still fitting within the tight space between the neutron detector ball and the vacuum chamber, as shown in Figures~\ref{fig:secView} and~\ref{fig:electronDetector}. Each \ac{ED} consists of two 140 mm $\times$ 295 mm $\times$ 3 mm EJ-200 plastic scintillator panels sandwiched between two dual-column readout boards, similar to the RVMD. Since many neutrons intersect electron detectors prior to reaching the neutron detector ball, the two scintillators serve to preferentially detect electron hits. Each scintillator has cutouts on each corner to allow for structural supports to be in-plane with the scintillators to further minimize the thickness of each detector. The boards and scintillator panels are mated to each other using a 3D printed shell made of carbon fiber-reinforced filament. 3D prints are used in place of machined metal parts to be able to iterate quickly and produce small features that would be difficult to machine. A 1 mm thick aluminum sheet and strips of silicone rubber prevent optical crosstalk between scintillators and stop recoil protons and electrons from causing additional triggers. Each panel is wrapped in a layer of specular reflector film with a 98\% reflectivity rate \cite{3M_ESR_2020} to increase the internal reflection of the detectors, then wrapped in gaffer's tape to protect the film and scintillator from scratches. A final two layers of aluminum tape block ambient light from entering the detectors.

The eight EDs are bolted to an aluminum frame which suspends itself from the internal walls of the neutron detector ball using adjustable feet. Six EDs are mounted upright and two are mounted horizontally beneath the vacuum chamber. The two horizontal detectors have additional 3D printed supports beneath them.

\subsection{Neutron Detectors}
\begin{figure*}
    \centering
    \includegraphics[width=0.8\linewidth]{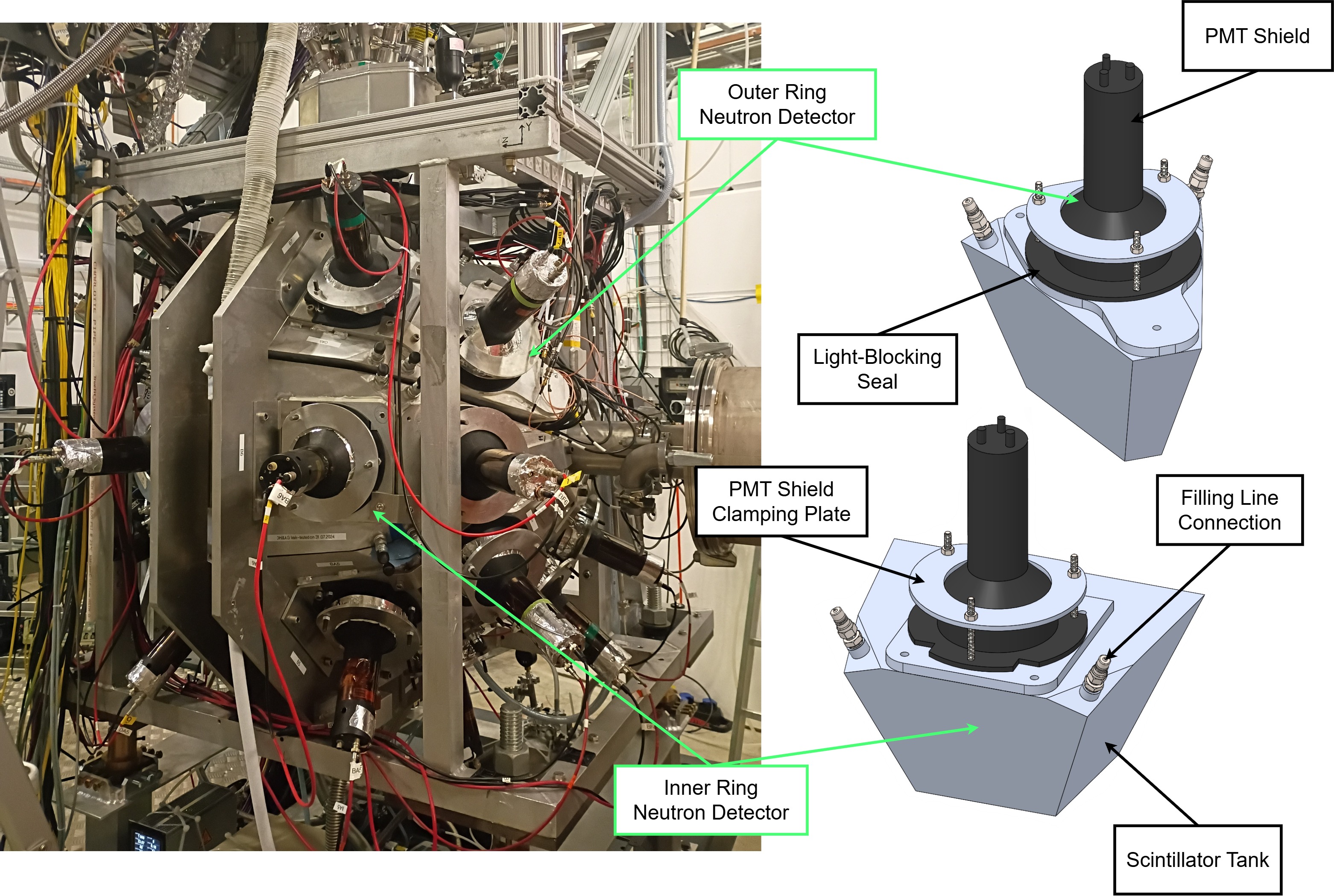}
    \caption{Full neutron detector ball assembly installed on the MuFusE experiment at the \textpi{}E1 beamline at PSI and neutron detector CAD models, showing key features on detector exterior.}
    \label{fig:neutronDetectorBall}
\end{figure*}

The \acfp{ND} are designed to detect interactions from 14.1 MeV DT and 2.45 MeV DD fusion neutrons and their products. Each \ac{ND} consists of an aluminum tank filled with liquid scintillator optically coupled to a PMT via a borosilicate window. The neutron detector ball comprises up to 28 \acp{ND}, 25 of which were populated during the 2025 beam campaign. The neutron detector ball and individual detectors are shown in Figure~\ref{fig:neutronDetectorBall}. 

The segmentation of the neutron detector ball was selected to allow for adaptable experimental configuration. The detector size was chosen to provide angular resolution by localizing interactions to a particular detector, while limiting the amount of passive material from scintillator housing walls and requiring a moderate number of digitizer readout channels. The detector ball is split into four rings of detector segments along the beam axis with each layer consisting of seven detectors. Three detectors were removed from the upper portion of the array during commissioning and physics data-collection during the 2025 beam campaign to allow for access to the vacuum chamber. The 25 installed detectors provide 72\% geometric coverage surrounding the \acf{DAC}, determined using a \ac{CAD} model. Because of the muon beam pipe and optics system lens on either side of the \ac{DAC}, the neutron detector ball must have a round opening on each side. In order to maximize coverage under this constraint, there are two different tank shapes for the \acp{ND}. The \acp{ND} in the inner rings of detectors are larger, with overall dimensions (excluding PMT assemblies) of 290 mm $\times$ 383 mm $\times$ 213 mm. The smaller, or outer ring \acp{ND} are 340 mm $\times$ 298 mm $\times$ 218 mm, excluding the PMT assemblies. The large and small detectors contain 11.2 and 7.4 L of liquid scintillator, respectively.

EJ-309 liquid scintillator from Eljen Technology was chosen for the detectors due to its strong \acf{PSD} capability, which enables separation of nuclear-recoil events induced by fast neutrons and electron-recoil events induced by gamma-ray or electron interactions. The EJ-309 scintillator also has relatively low toxicity and high flash point compared to xylene-based scintillators commonly used in neutron detection~\cite{Laplace_2020,KAPLAN2013463}. The shells containing the scintillator have 3 mm thick welded aluminum walls in order to provide sufficient neutron transparency, structural integrity, and light-tight containment of the fluid. The interior of each shell is coated with EJ-522 reflective paint (similar to EJ-510 reflective paint \cite{eljen_ej510}) to enhance reflection and improve light collection. Welded seams on the shells are coated in Torr Seal epoxy to prevent leaks. 

The welded shells have an opening for a borosilicate window, which is attached to the shell using Torr Seal epoxy. The window serves as the optical interface for a Hamamatsu R1476-02 \ac{PMT}, optically coupled to the window using EJ-550 optical grease \cite{eljen_ej550}. The \ac{PMT} is secured to the window using a clamping plate around its magnetic shield which is held in place using threaded rods and jam nuts. The \ac{PMT}-window interface is covered by a light-shielding sleeve and aluminum tape to minimize background from ambient light. The \ac{PMT}s were biased at $-1900$ V during the 2025 beam campaign, supplied by one CAEN SY5527LC high voltage system, with overcurrent protection for the full array. 

For the liquid scintillator to perform optimally, contact between the scintillator and air must be kept minimal to prevent dissolved oxygen from degrading the optical properties and scintillation yield of EJ-309. To minimize oxygen exposure, the \acp{ND} and transfer lines are flushed with nitrogen gas prior to filling. The nitrogen lines and transfer lines are connected to the \ac{ND} tanks using self-sealing quick disconnects, which are connected to the welded shell using NPT threads. Scintillator is then pumped in from a pre-sparged barrel via a peristaltic pump with a return gas line. A small, compressible inert gas void is left inside the detector to accommodate thermal expansion of the scintillator fluid. During filling, the detectors are positioned on an angled jig such that the meniscus of the scintillator can be observed through the PMT mount window to ensure the proper amount of inert gas is left in the detector.

\section{Data Acquisition}\label{sec:DAQ}

\begin{figure*}
    \centering
    \includegraphics[width=\linewidth]{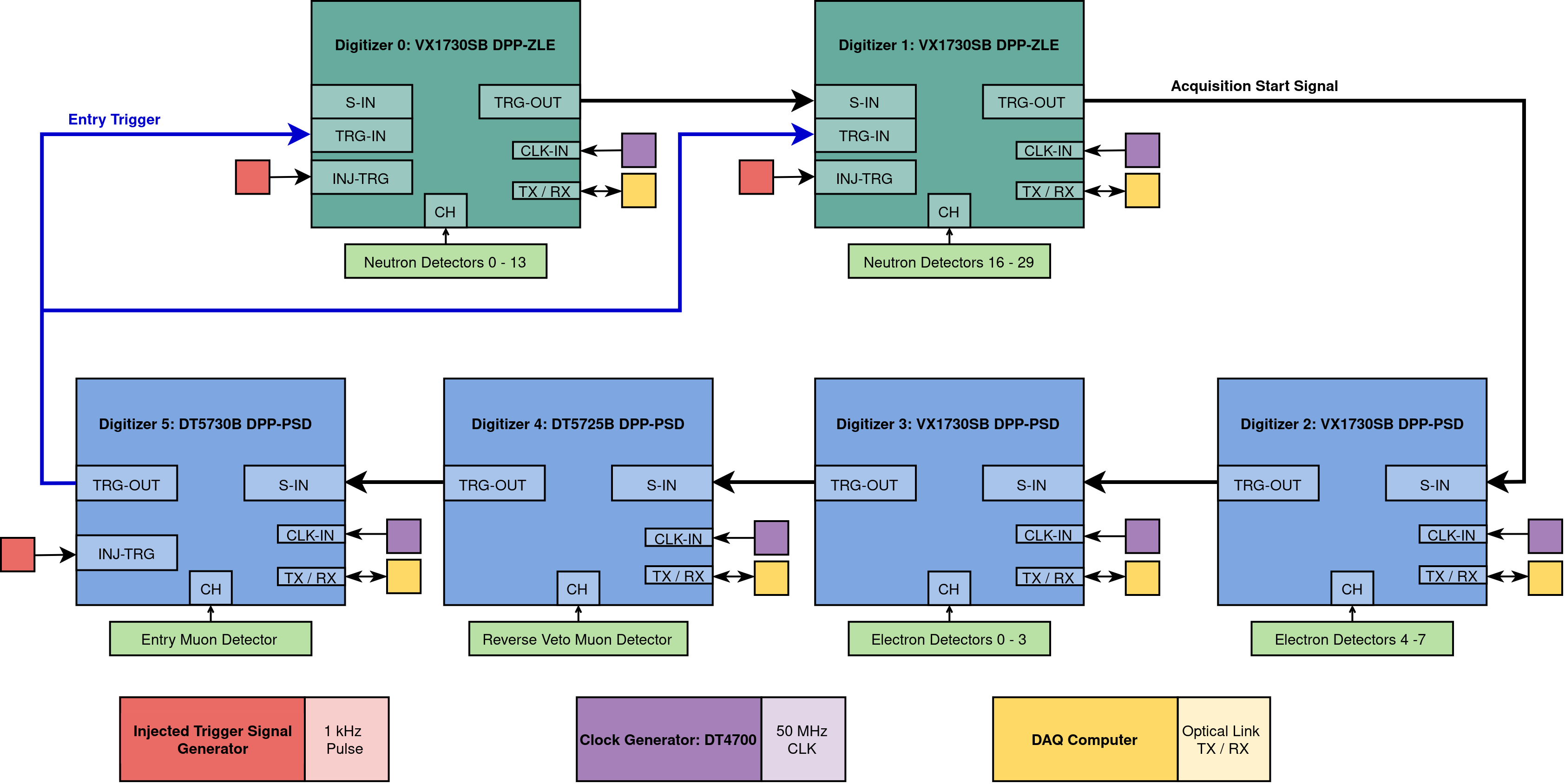}
    \caption{Data acquisition (DAQ) block diagram for the MuFusE detector systems.  The trigger logic is shown, where a detection in the \acf{EMD} triggers digitization of the NDs via the DPP-ZLE firmware. Other digitizers run the DPP-PSD firmware.  The ND digitizers receive an injected trigger signal, allowing for digitization of periods uncorrelated from an entry detection.  The \ac{EMD} digitizer also receives the injected trigger signal, where it is registered as a hit.  All digitizers use a shared 50 MHz clock for timing synchronization.  Data is read out to the DAQ computer using an optical link. }
    \label{fig:DAQ}
\end{figure*}

The MuFusE \acf{DAQ} is designed to support offline event building and analysis of \ac{DD} and \ac{DT} fusion events, while managing total readout bandwidth and the volume of data saved to disk. Six digitizers record signals from the detector suite via hit-level or waveform recording firmware, and are connected to a shared clock generator to ensure synchronization during data acquisition, as shown in Figure \ref{fig:DAQ}.  The muon and electron detectors are read out using hit-level firmware, and the neutron detectors are read out using waveform recording firmware, due to the high potential for pileup in the NDs.

\subsection{Digitizer Hardware}
The DAQ comprises six CAEN digitizer modules.  The electron and neutron detectors are read out by four VX1730SB VME boards which digitize at 500 MS/s with 14-bit resolution. The muon detectors are read out by DT5730B ({EMD}) and  DT5725B ({RVMD}) desktop units that sample at 500 MS/s and 250 MS/s, respectively, with 14-bit resolution. During the 2025 beam period, 68 of the 80 available digitizer channels were populated. Data from all modules is transferred to the DAQ computer via a CAEN CONET optical link protocol at up to 80 MB/s per link. 

The \ac{ADC} on all digitizers receives a 50 MHz external clock signal, distributed by a CAEN DT4700 clock generator. The daisy-chained acquisition start signal issued via the S-IN (Start IN) of each digitizer at the beginning of every run ensures synchronization independent of the firmware mode in which each unit is operating.

\subsection{Muon and Electron Detector Readout}
We read out the muon and electron detectors using CAEN DPP-PSD firmware, operating in self-triggered, hit-level mode.  For each channel's threshold crossing, the firmware records a timestamp, a summed charge proportional to pulse energy, and the summed charge over a shortened gate duration which can be used for rudimentary pulse-shape cuts. Digitizer and pulse-processing settings were selected per detector-family given different pulse shapes and amplitude regions of interest, and are listed in Table~\ref{tab:psd_gates}.

\begin{table*}
  \centering
  \caption{Digitizer settings by detector family. The \ac{RVMD}, \ac{EMD}, and \ac{ED} channels use CAEN DPP-PSD firmware with on-board charge integration. The \ac{ND} detectors are read out with CAEN ZLE firmware recording waveforms and their summation gates are applied offline.}
  \label{tab:psd_gates}
  \scriptsize
    \setlength{\tabcolsep}{6.5pt}
  \begin{tabular}{llcccccc}
    \toprule
    Detector & Digitizer & Firmware & Dynamic & Charge sensitivity & Short & Long & Pre-trigger \\
    Family   &           &          & range (V$_\mathrm{pp}$) & (fC/(LSB$\cdot$V$_\mathrm{pp}$)) & gate (ns) & gate (ns) & gate offset (ns) \\
    \midrule
    RVMD & DT5725B           & DPP-PSD & 2.0 & 40 & 80  & 300 & 64 \\
    ED  & 2$\times$ VX1730SB & DPP-PSD & 2.0 & 40 & 120 & 360 & 40 \\
    EMD  & DT5730B          & DPP-PSD & 2.0 & 40 & 80  & 300 & 50 \\
    ND   & 2$\times$ VX1730SB      & DPP-ZLE                             & 0.5 & N/A & 88\textsuperscript{a} & 400\textsuperscript{a} & 16\textsuperscript{a} \\
    \bottomrule
  \end{tabular}

  \vspace{2pt}
  \raggedright\scriptsize
  \textsuperscript{a}Applied offline.
\end{table*}

Neighboring channel-pair board-level coincidence logic is enabled for the \ac{RVMD} and \ac{ED} detector channels, requiring simultaneous signals on channels connected to the same physical scintillator panel (i.e. channels on the top and bottom of the same panel) in order to be written to disk. Doing so suppresses false-positive hits and dark noise, and particle identification is further enhanced by double panel logic implemented during offline analysis requiring an additional coincidence across separate scintillators. The four readout channels of the \ac{EMD} are able to trigger independently, but have been grouped into two pairs for output trigger generation from the DT5730B.

\subsection{Neutron Detector Readout}
Up to 28 neutron detector channels are read out using the CAEN Zero Length Encoding (ZLE) waveform acquisition firmware running on two VX1730SB modules. Rather than recording continuously, ZLE suppresses samples consistent with channel baseline and stores only regions of interest (ROIs) around threshold-crossing pulses for each channel, resulting in a manageable data rate. For each ROI, a look-back window of 48 ns prior to threshold crossing and a look-forward window of 104 ns after the signal returns below threshold are recorded, preserving pre-pulse baseline and the full pulse tail required for offline PSD computation. If the signal recrosses the threshold during the look forward window, the ROI is extended accordingly. A single acquisition record may contain multiple ROIs per channel, allowing pileup from successive fusion neutrons arriving within the same acquisition window to be captured and analyzed in offline analysis.  The crossing threshold to begin ZLE readout was set to 50 \ac{ADC} counts for all channels, with an input dynamic range for the ZLE digitizers of 0.5 Vpp. The PMT signals received by the digitizers exhibit pulse peak amplitudes between 4--16 mV per MeV of electron-equivalent energy deposition, determined following the calibration procedure discussed in Section~\ref{sec:calib}.

We use ZLE rather than hit-level DPP-PSD readout, because the high neutron multiplicity during DT fusion events produces overlapping pulses, or pileup. This pileup can result in PSD miscalculation and missed hits, complicating analysis of fusion events. The ZLE firmware enables collection of essentially full waveforms over multiple microseconds of event duration for offline analysis.

\subsection{Triggering Scheme}
The ZLE firmware only supports global triggering. It was configured during beam-on data collection to receive an external trigger generated by a coincident hit on either pair of channels in the \acf{EMD}, indicating that a muon may have entered the sample volume. Enumerating the four readout channels of the \ac{EMD} as 1-4, a transistor-transistor logic (TTL) trigger signal is generated for \ac{EMD} hits satisfying the logic of (EMD1$\wedge$EMD2)$\vee$(EMD3$\wedge$EMD4). The TTL trigger signal is sent from the \ac{EMD} DT5730B TRG-OUT port, split, and sent to both TRG-IN ports of the VX1730SB digitizers running the ZLE firmware. Upon receiving the external trigger, the digitizers open a 12 \textmu s acquisition window spanning 1.9 \textmu s before the trigger and 10.1 \textmu s after the trigger. The pre- and post-trigger durations are set to encompass the full duration of the \textmu CF cycle and subsequent muon decay. The system cannot be retriggered during an open acquisition window, so a subsequent muon hit on the \ac{EMD} does not extend the acquisition window, but it is still recorded as a hit-level event on the \ac{EMD}. This induces a non-paralyzable deadtime of 12 \textmu s per ZLE trigger, or about 7-8.5\% deadtime at a nominal 6--7 kHz output trigger rate for ZLE acquisitions.

\subsection{Injected Trigger}
ZLE trigger signals are also generated by a 1 kHz pulse signal generated by a signal generator which is split threefold and fed to each VX1730SB digitizer hosting ND channels and the DT5730B hosting the EMD channels. The injected trigger provides a known correlated feature across all digitizer data streams (that is, the two ZLE boards along with the hit-level events from the DPP-PSD firmware digitizers), and can be used to monitor any residual inter-board timing or triggering offsets that may occur over a run. This injected signal also provides an external trigger for the ZLE digitizers, and as such opens an acquisition window for recording ND activity uncorrelated with detected muon arrivals. This provides a continuous sampling of ambient background during data collection, along with the means to determine an absolute efficiency for the \ac{EMD}, as discussed in Section~\ref{sec:det:muon}. 

\subsection{Data Volume and Storage}
At a nominal 6--7 kHz output trigger rate from the \ac{EMD}, the DAQ system produces approximately 100 GB/hour of raw data with a filled DT sample. The ZLE-compressed waveform readout of the \ac{ND} channels is responsible for more than 90\% of the readout bandwidth. With an empty or deuterium-deuterium sample, the readout bandwidth drops by roughly 40\% from the lack of fusion activity within the detectors. During the 2025 beam period, approximately 6 TB of detector data was collected from commissioning and physics runs.

\section{Detector Performance and Calibration}\label{sec:detectorPerformance}

\subsection{Muon Detectors}
\label{sec:det:muon}
Event hit amplitudes on the \ac{EMD} and \ac{RVMD} are stored by the DPP-PSD firmware as 12-bit integers after on-board charge integration of pulses. For each scintillator layer (i.e. the \ac{EMD} and each \ac{RVMD} panel), the detector's readout channels are gain-equalized and calibrated by matching the peaks of the observed spectra to that expected from \ac{MC} simulations of through-going muons and/or electrons at the nominal selected beam-momentum of 46 MeV/c. Hits on each pair of readout channels for the \ac{RVMD} panels are coincidenced at the board level and are inherently stored in pairs which are then averaged offline to produce a resulting amplitude. Hits across the four \ac{EMD} readout channels are coincidenced offline with a window of $\pm48$ ns and similarly averaged. 
\begin{figure*}
  \centering
  \begin{subcaptiongroup}
    \begin{subfigure}[b]{0.48\textwidth}
      \includegraphics[width=\linewidth]{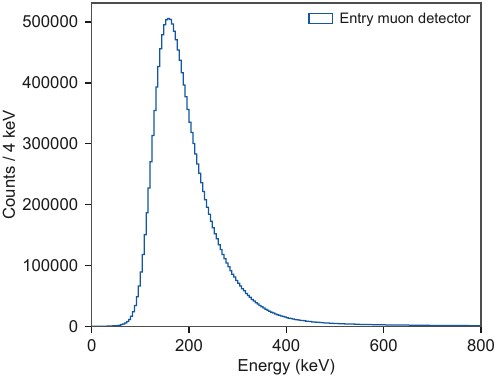}
      \caption{}
      \label{fig:entry}
    \end{subfigure}
    \hfill
    \begin{subfigure}[b]{0.48\textwidth}
      \includegraphics[width=\linewidth]{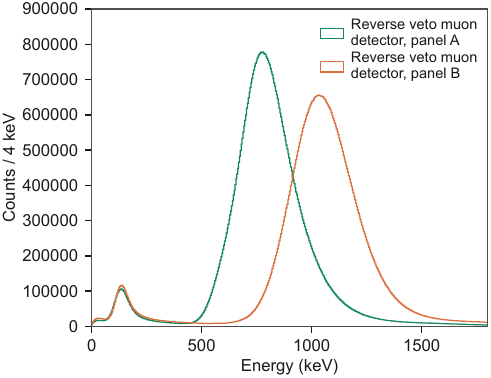}
      \caption{}
      \label{fig:rv}
    \end{subfigure}
  \end{subcaptiongroup}
  \caption{Observed hit-spectra in the \acf{EMD} (left) and \acf{RVMD} (right). Hit amplitudes have been averaged across coincident channels, and calibrated to keV by peak-matching the spectral peaks to \ac{MC} of 46 MeV/c muons (\ac{EMD} and \ac{RVMD}) or electrons (\ac{RVMD}). Panel B of the \ac{RVMD} is downstream of panel A, and so its muon-peak is shifted toward higher energies as the muon slows down by passing through material. }
  \label{fig:rv_and_entry}
\end{figure*}

Resulting sample spectra from a commissioning beam run are shown in Figure~\ref{fig:rv_and_entry} for the \ac{EMD} and each \ac{RVMD}. The \ac{EMD} spectrum shows a broadened Landau distribution from above-minimally-ionizing beam muons passing through the thin scintillator \cite{pdg2026}. The increased thickness of the \ac{RVMD} panels allows two peaks to be resolved: an upper one corresponding to beam muons and a lower one from fast electrons which are present as a sub-dominant species within the beam. The electron peak on the \ac{RVMD} may include contributions from muon-decay electrons arising from muon stops within the experiment. The downstream \ac{RVMD} panel B exhibits a shifted location for its muon peak as the muons reaching it have been degraded by panel A and the separating aluminum sheet, and so have higher stopping power as they slow down. As the \ac{EMD} scintillator is so thin, fast electrons are below its detection threshold, so it only resolves a single peak from the low-energy muons in the beam which have stopping power well above that of a minimally-ionizing particle.

\begin{figure}
\centering
\includegraphics[width=0.5\linewidth]{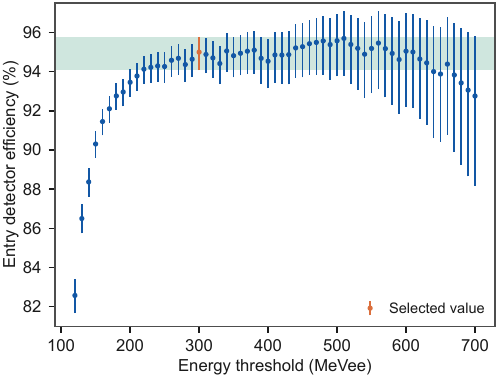}
\caption{Entry detector efficiency determined from injected trigger events versus energy threshold to select candidate fusion events. Uncertainties are $1\sigma$ Clopper-Pearson intervals~\cite{10.1093/biomet/26.4.404}, and the selected value at 300 MeVee threshold is highlighted in orange and additionally shown as the green band.}
\label{fig:entry_efficiency}
\end{figure}

The overall detection efficiency of the \ac{EMD} to beam muons was determined using the injected trigger from data collected with a \ac{DT}-filled cell. Determining this efficiency allows for the calculation of absolute muon-rates into the apparatus, and constrains the impact from having multiple simultaneous muons within the diamond anvil cell during the analysis of fusion events. We first examine events triggered by the external injected trigger as opposed to the \ac{EMD} itself. Second, we look for evidence that a muon coincidentally stopped within the cell during this acquisition window and began to catalyze fusion based on the total linearized energy, as described later in Section~\ref{sec:event_selection}. We select events with a total linearized neutron detector energy above a given threshold, then look for the fraction of these events where an entry detector hit was recorded prior to the fusion activity beginning. In Figure~\ref{fig:entry_efficiency}, we scan the derived entry detector efficiency versus the total energy threshold. At a selected threshold of 300 MeVee, we find a nominal muon-detection efficiency for the \ac{EMD} of $95.0^{+0.8}_{-0.9}\%$. Below this threshold, we find that we begin to accept events which are not associated with the muon stopping within the cell (e.g. off-axis muon stops in the apparatus or cosmic rays), artificially decreasing the efficiency estimate. Above this selected value, we lose statistics as the total energy yield from fusion events exhibits an exponential distribution, as shown in Figure~\ref{fig:energy_distribution}, resulting in decreased precision on the detection efficiency.

\subsection{Electron Detectors}
\begin{figure}
\centering
\includegraphics[width=0.7\linewidth]{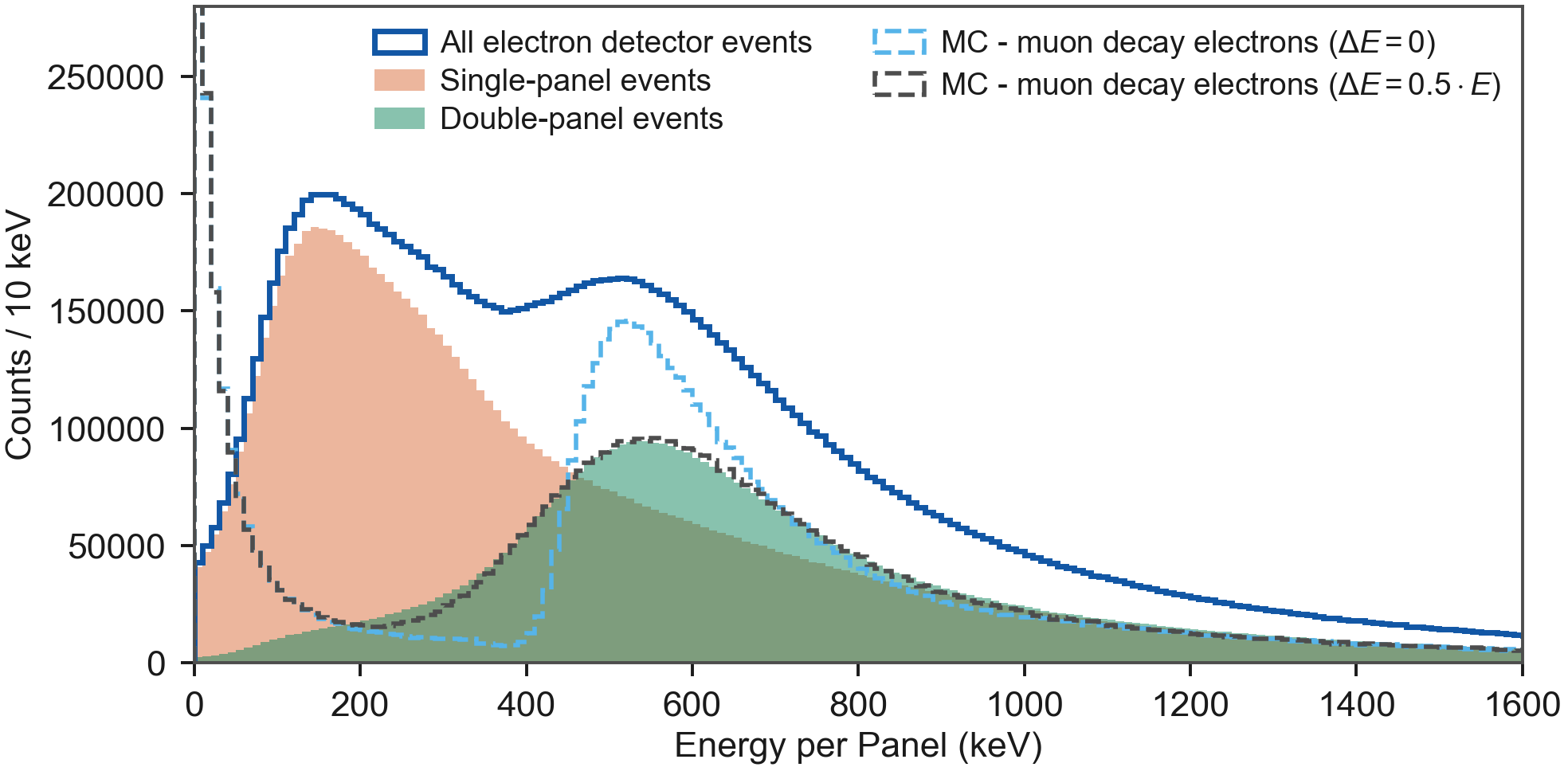}
\caption{Observed hit-spectra in the \acf{ED}, divided into single-panel and double-panel events. Hits are calibrated into keV by matching the spectrum mode of double-panel events to \ac{MC} simulations of muon-decay electrons. MC spectra are shown both with perfect energy resolution ($\Delta E=0$), and broadened by $\Delta E = 0.5\cdot E$ which resembles the observed spectrum in data. The MC spectrum has been scaled to match the normalization of double-panel counts above 400 keV as observed in the data.}
\label{fig:electron_spectra}
\end{figure}

Data from each \ac{ED} was treated similarly to the \ac{RVMD} as they share readout topology, with each consisting of two physical scintillator panels instrumented by two board-level coincidenced readout channels. The amplitude spectra for the \acp{ED} were calibrated by matching their spectrum peak to that from \ac{MC} simulations of muon-decay electrons originating from the sample volume, and coincident hits across readout channels sharing a panel were averaged to produce a resulting amplitude. Hits on each panel of an \ac{ED} are designated as single-panel or double-panel using a coincidence window of 48 ns. True decay-electron events are expected to produce double-panel events as they can punch through both panels, whereas background events produced by the interactions of neutral particles (such as neutrons or gammas) with the panel largely result in only single-panel energy depositions. Figure~\ref{fig:electron_spectra} shows a sample spectrum across the \ac{ED} array data taken with beam onto an empty diamond anvil cell. Double-panel events exhibit higher energy deposition per panel than single-panel events, and we find good resemblance above a $\sim100$ keV detection threshold between the observed double-panel spectrum and decay-electron \ac{MC}, after applying a phenomenological detector response model supposing a broad full-width-at-half-maximum (FWHM) energy resolution of $\Delta E \approx 0.5 \cdot E$.

\subsection{Neutron Detectors}
\begin{figure*}
\centering
\includegraphics[width=\linewidth]{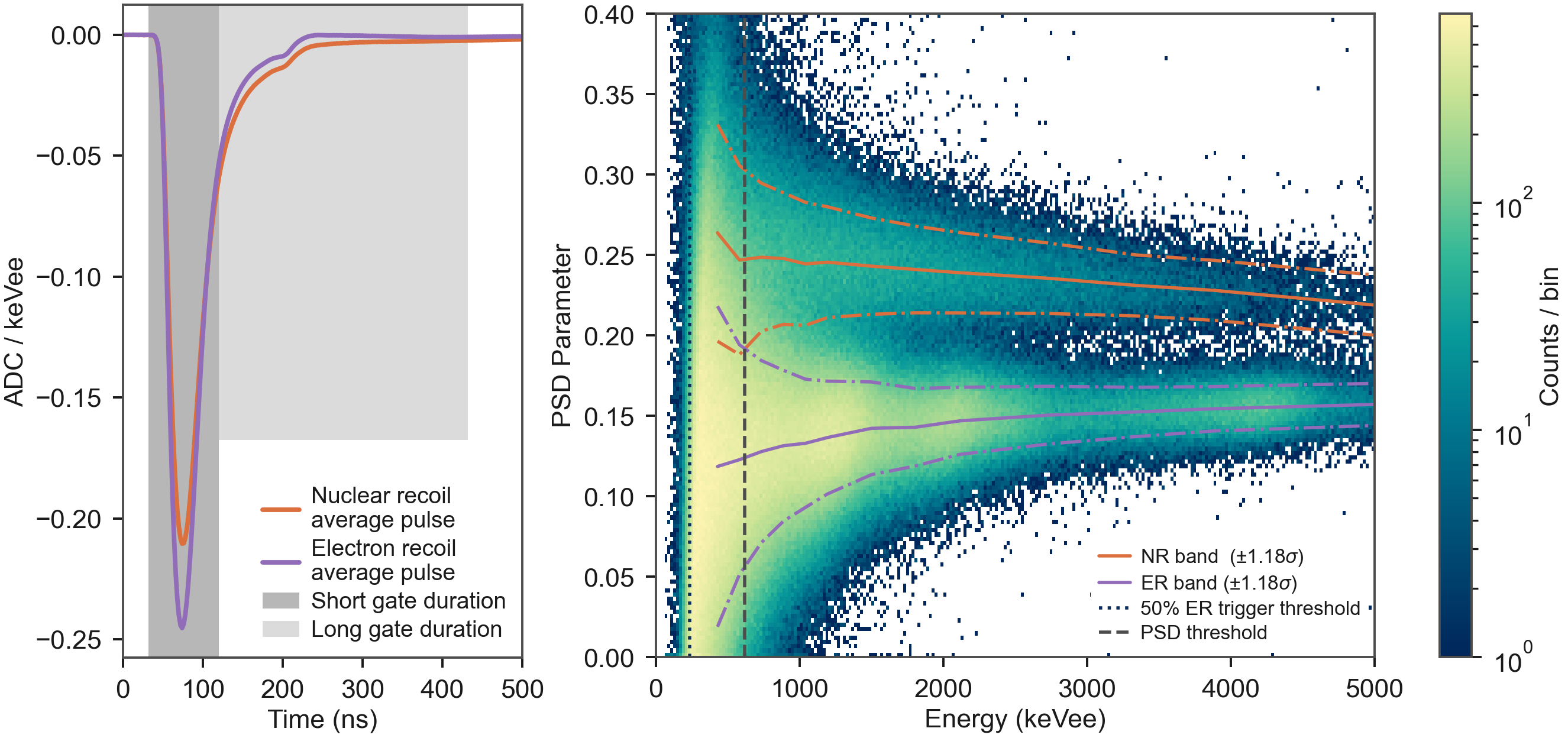}
\caption{Left: Average nuclear-recoil (NR) and electron-recoil (ER) pulse shapes for events between 2000--3000 electron-equivalent keV (keVee) for neutron detector 11. The short- and long-gate integration windows are shown in gray. Right: Pulse-shape discrimination parameter (PSD) versus energy from AmBe source deployment for neutron detector 11, with fitted PSD selection bands. The 50\% ER threshold (dotted line, described in Section~\ref{sec:calib}) and PSD threshold (dashed line) energies are also shown. }
\label{fig:det_example}
\end{figure*}

Calibration data was collected for the \ac{ND}s by deploying radioactive sources inside the center of the neutron detector ball with the beam turned off, with the vacuum chamber and components therein removed to reduce attenuation between the sources and the detector volumes. Calibration \ac{MC} simulations were generated with the same modifications. During calibration, the ZLE readout digitizer boards for the \ac{ND}s were operated using a shorter acquisition window of 1.2 \textmu s, in a mode whereby any readout channel crossing 60 ADC above baseline could self-trigger the ZLE acquisition of that entire board. The deployed sources consisted of three $\gamma$-ray emitters ($^{137}$Cs, $^{54}$Mn, and $^{60}$Co) and an AmBe neutron source. A dataset was also collected without a deployed source to measure the intrinsic background of the detectors.

From triggered ZLE events, we produce hit-level products akin to those produced by the DPP-PSD firmware by integrating baseline-subtracted pulse ADC values over long- and short-gate windows as listed in Table~\ref{tab:psd_gates}, referring to these integrals as $\ell$ and $s$ respectively. We use a tail-fraction pulse-shape discrimination variable of $\text{PSD}=1-\tfrac{s}{\ell}$ for particle-identification within the EJ-309 scintillator. Examining AmBe source calibration data produces two bands with respect to this PSD variable: an upper band corresponding to nuclear-recoil (NR) events as induced by neutrons interacting directly with protons within the scintillator and a lower band from electron-recoil (ER) interactions. Binning over slices in $\ell$, we fit the distribution of the PSD parameter to a mixture of two Gaussians which allow us to determine amplitude-dependent selections for ER and NR-type events. The median and $\pm1.18\sigma$ (1 FWHM) ranges for the two Gaussians are shown in Figure~\ref{fig:det_example} for an example neutron detector, following energy calibration as described in Section~\ref{sec:calib}.

\subsubsection{Baseline Noise}
\label{sec:baseline_noise}
\begin{figure}
    \centering
    \includegraphics[width=0.5\linewidth]{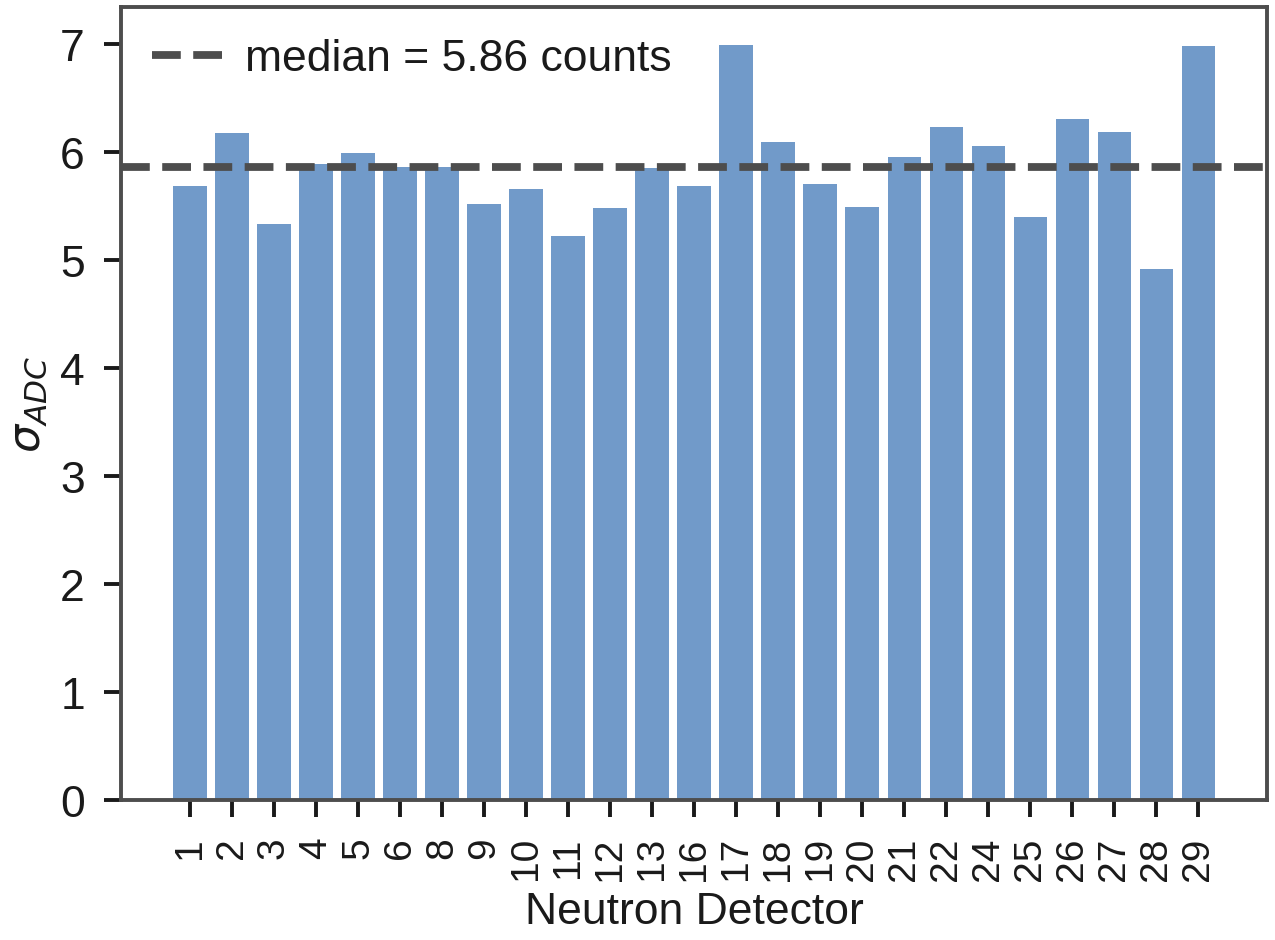}
    \caption{The noise per ND, indexed by digitizer channel, in units of ADC.  The $\sigma_{\mathrm{ADC}}$ is computed from a fit to the center of a histogram of baseline-subtracted ADC counts in the ZLE look-back window of a background-only dataset.}
    \label{fig:ADCNoise}
\end{figure}

We quantify the noise in the ND using the ZLE lookback window, since this portion of the trace should be relatively signal-free.  Using a background-only dataset (no beam, no calibration source), we histogram the waveform baseline-subtracted ADC counts per detector in this window and fit a Gaussian to the center of the distribution, avoiding regions of the histogram contaminated by signal and non-Gaussian noise.  Figure \ref{fig:ADCNoise} shows the extracted $\sigma_{\mathrm{ADC}}$ for each ND.  The median value of $\sigma_{\mathrm{ADC}}$ is 5.86 counts, and the noise is relatively consistent across channels.

\subsubsection{Detector Calibration}
\label{sec:calib}
We wish to establish calibrations for the response of our neutron detectors to energy depositions within their scintillator volume. For each detector, this requires establishing the gain-scaling between collected PMT-charge and energy deposition, the trigger turn-on behavior, and the detector's energy resolution. Due to the broad energy resolution of the neutron detectors, sharp peaks from the calibration spectra are not resolvable in the data. Therefore, we simulate the gamma rays passing through the detector array using a high-fidelity simulation and match simulation results with data using a parameterization of the detector response. We first establish a coarse calibration by aligning the falling edge of each broad calibration feature with the average of the true energy of the Compton edge and containment-peak for each gamma ray. Then, we co-fit the full set of detector response parameters using a least-squares minimization, with the coarse calibration as a starting point. We refer to the calibrated energy of the neutron detectors' response in units of electron-equivalent keV or MeV (keVee or MeVee, respectively), as all of our calibration features rely on electron-recoil events coming from $\gamma$-ray interactions in the detector. As discussed in detail later, nuclear-recoil events induced by neutron interactions with protons within the scintillator exhibit a quenched light yield as compared to an equivalent energy electron-recoil interaction.

\begin{figure*}
\centering
\includegraphics[width=\linewidth]{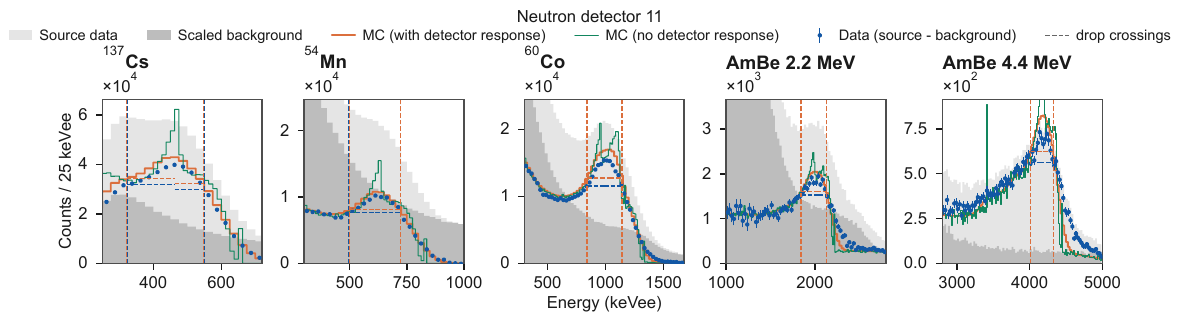}
\caption{Example calibration spectra for neutron detector 11, after fitting. Counts from source data (light gray shading), along with the scaled background (dark gray shading) are shown, along with the calibration spectra (blue points) coming from their subtraction. The calibration spectra are compared to \ac{MC} simulations of the various sources after applying energy-resolution smearing and trigger turn-on effects (orange). MC simulations with perfect detector response are shown at $2\times$-finer binning (green) and resolve more peak structure than the resolution-broadened MC or data exhibit. The energies of the 25\% peak drop-points used for calibration are shown as the vertical dashed lines for both data and MC. The MC spectra have been scaled by the calibration run livetimes and the sources' certificate activity values. The displayed binning ranges correspond to the event-sum regions of interest (ROI) for each spectra.}
\label{fig:single_detector_calibration}
\end{figure*}

From the four deployed calibration sources, we identify five peak features which we use to calibrate the response of the detectors to electron-recoil events, as shown following calibration in Figure~\ref{fig:single_detector_calibration} for an example neutron detector and Figure~\ref{fig:calib_spectra} across the detector array. The $^{137}$Cs (emission at 662 keV) and $^{54}$Mn (835 keV) sources each produce a peak in their amplitude spectra from their primary $\gamma$-ray. The decay of $^{60}$Co produces two separate $\gamma$-rays at 1173 keV (99.85\% emission probability) and 1332 keV (99.98\% emission probability), which are only resolved as one common feature due to the energy resolution of the detectors. Additionally, despite functioning primarily as a neutron source, the AmBe source produces our two highest-energy gamma calibration features: firstly, 2.2 MeV $\gamma$-rays arising from $p(n,\gamma)D$ reactions from neutron captures on hydrogen (primarily within the liquid scintillator itself), and secondly, 4.44 MeV $\gamma$-rays from $^{12}$C$^*$ de-excitation within the source, which may accompany neutron emission~\cite{Ito:2023jid}. Figure~\ref{fig:single_detector_calibration} shows a \ac{MC} simulation of each peak feature (in green) prior to applying our detector response model. Due to the relatively large volume of the \ac{ND} detectors, we identify from \ac{MC} simulations of the sources and detector geometry that the energy spectra resulting from the calibration source deployments exhibit a mixture of single-Compton events, along with multiple-scatters within a single detector segment. As seen in Figure~\ref{fig:single_detector_calibration}, detector segments do not have sufficient energy resolution to resolve $\gamma$-ray Compton edges separately from containment peaks arising from multiple interactions, and as such, one broad peak feature is observed with contribution from both. 

We model the long charge-integral, $\ell$, of each detector to depend quadratically on the deposited energy, $E$, as
\begin{equation}
\label{eq:quad}
    \ell (E) = b_0 + b_1  E+b_2 E^2,
\end{equation}
to allow for possible detector non-linearity, where $b_0$, $b_1$, and $b_2$ are calibration coefficients. We model the energy-resolution broadening of each detector to be a Gaussian with mean zero and standard deviation
\begin{equation}
\label{eq:res_term}
    \sigma(E) = \sqrt{a_0^2+a_1^2E+a_2^2E^2},
\end{equation}
where each term corresponds to a commonly attributed source of variance for liquid scintillator detectors \cite{dietze_klein_1982}: $a_0$ being constant baseline noise, $a_1$ representing Poissonian fluctuations in light yield, and $a_2$ allowing for resolution scaling with energy, which can arise from various sources, including amplifier noise or position-dependent light collection within the detector volume. Finally, we consider each detector's trigger-threshold turn-on efficiency to be a log-normal cumulative distribution function of the long charge-sum $\ell$:
\begin{equation}
    \varepsilon_\text{trigger}(\ell) = \frac{1}{2}\left[1 + \operatorname{erf}\left(\frac{\ell_{50\%}\cdot \ln(\ell/\ell_{50\%})}{\sqrt{2}\,w}\right)\right],
\end{equation}
where $\ell_{50\%}$ is the amplitude corresponding to a 50\% trigger probability, and $w$ is a trigger turn-on width parameter, both in pulse charge-integral units for each channel. 

We calibrate each detector individually on account of the large spread in gains exhibited across the detector array, and to allow for per-detector differences in energy resolution or response nonlinearity. For each detector, we prepare calibration spectra by binning the charge integral of triggered pulses and select events within $\pm3\sigma$ ($\pm1\sigma$) of the median of the detector's electron-recoil PSD band for the gamma sources (AmBe source). We then subtract the livetime-scaled and equivalently prepared background spectrum. Calibration spectra pre- and post-background subtraction are shown in Figure~\ref{fig:single_detector_calibration} for one example neutron detector.

We establish an initial coarse detector calibration by selecting the charge-sum values corresponding to the 50\% falling edges between each calibration feature's peak and rightward baseline. These 50\% falling edges are quadratically fit to the average of the Compton edge and containment peak of the responsible $\gamma$-ray according to Equation~\ref{eq:quad}. We use these initial coefficients as starting parameters for an improved calibration that co-fits between data and \ac{MC}. For this co-fit, long-gate charge sums, $\ell$, within data are then transformed to energy values according to the inverse-quadratic of Equation~\ref{eq:quad}:
\begin{equation}
    E(\ell) =\frac{-b_1+\sqrt{b_1^2-4b_2(b_0-\ell)}}{2b_2}.
\end{equation}
Additionally, the \ac{MC} spectrum is broadened to reflect the imperfect energy-resolution exhibited by the detectors by convolving with the energy-dependent detector resolution model described by Equation~\ref{eq:res_term}. 

For a given set of detector response parameters, $(a_0,a_1,a_2,b_0,b_1,b_2, \ell_{50\%}, w)$, we determine the left and right drop-points where each calibration peak from both data and \ac{MC} decreases 25\% from its peak-value with respect to the feature's rightward baseline, as shown in Figure~\ref{fig:single_detector_calibration} for an example neutron detector. For some channel-feature pairings for $^{137}$Cs and $^{54}$Mn, the left portion of the spectrum does not fall by 25\% within the vicinity of the peak-feature. For such cases, we decrease the chosen drop point by increments of 5\% until the drop-point is defined within the data spectrum for that channel-feature pair. We then compute a least-squares calibration score
\begin{equation}
    S = \sum_{i=1}^5\frac{ (E_{L,i}^\text{data}-E_{L,i}^\text{MC})^2+(E_{R,i}^\text{data}-E_{R,i}^\text{MC})^2}{2},
\end{equation}
where $E_{L,i}^\text{data}$ represents the reconstructed energy of the left drop-point for the $i^{th}$ calibration feature in data; the right drop-points and features from \ac{MC} are labeled similarly. The calibration score may equivalently be expressed as a comparison between the centers and widths of each peak between data and \ac{MC} by defining $E_{C,i}=\tfrac{1}{2}(E_{R,i}+E_{L,i})$ and $E_{W,i}=\tfrac{1}{2}(E_{R,i}-E_{L,i})$. This expresses the score in terms of peak position and peak width, quantities more directly interpretable as scale and resolution comparisons:
\begin{equation}
    S =  \sum_{i=1}^5 \left[ (E_{W,i}^\text{data}-E_{W,i}^\text{MC})^2+(E_{C,i}^\text{data}-E_{C,i}^\text{MC})^2 \right].
\end{equation}
This calibration score was selected to be simpler to optimize than a spectrum-binned $\chi^2$ given the broad energy resolution of the detectors, while retaining sensitivity to both the scaling and resolution of the detectors' response.

We numerically minimize $S$ with respect to $(a_1,a_2,b_0,b_1,b_2)$ using \texttt{scipy}~\cite{2020SciPy-NMeth}. We estimate $\ell_{50\%}$ and $w$ by iteration: first fitting these parameters using our initial coarse calibration and minimizing $S$ with respect to its free parameters, then repeating the threshold-parameter estimates and the minimization of $S$ until both are stable. As the constant resolution term is largely degenerate with the energy-dependent terms over the energy range of our calibration features, we fix $a_0 = \sqrt{200\sigma_{\text{ADC}}^2 + 200^2\sigma_{\text{baseline-offset}}^2}\cdot\tfrac{1}{b_1}$. The first of these two terms reflects the per-sample noise $\sigma_{\text{ADC}}$ as determined in Section~\ref{sec:baseline_noise}. The second term reflects the error in a pulse's baseline estimate, which propagates to the whole 200-sample charge sum. To determine this, we consider the per-pulse baseline offset, defined as the difference between the digitizer's baseline estimate for the ZLE trace and the mean of the 8 samples preceding a particular pulse. $\sigma_{\text{baseline-offset}}$ is then determined phenomenologically from the correlation between this per-pulse baseline offset and the position of the $^{137}$Cs feature's 50\% falling edge. We recompute $a_0$ for each iteration of the fit with the updated value for the $b_1$ calibration coefficient.

\begin{figure}
\centering
\includegraphics[width=0.5\linewidth]{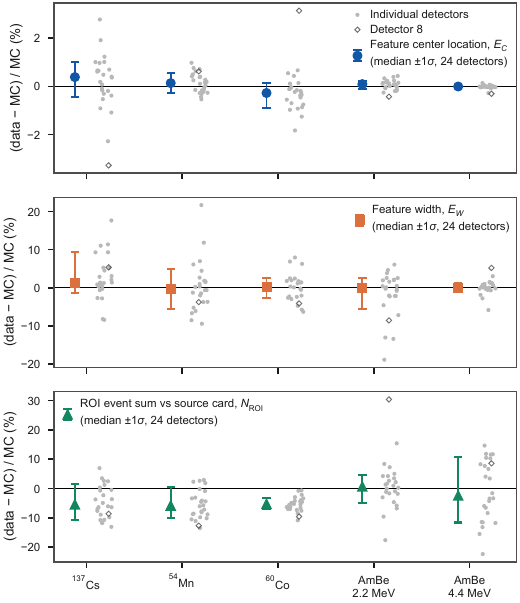}
\caption{Comparison between data and \ac{MC} for the calibration scaling quantity, $E_C$ (top), resolution quantity, $E_W$ (middle), and region of interest event-sum, $N_\text{ROI}$, following calibration fitting. For each calibration peak, values are shown for each individual detector, along with the array median and $\pm1\sigma$ range. }
\label{fig:feature_agreement}
\end{figure}

\begin{figure}
  \centering
  \begin{subcaptiongroup}
    \begin{subfigure}[b]{0.48\textwidth}
      \includegraphics[width=\linewidth]{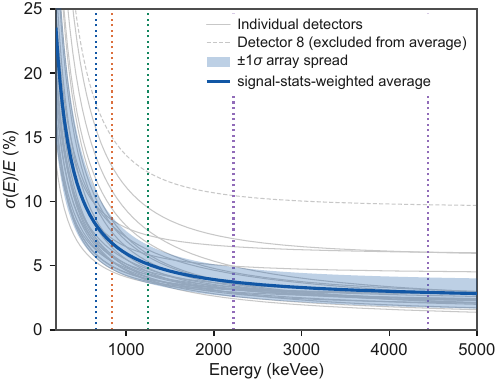}
      \caption{}
      \label{fig:resolution}
    \end{subfigure}
    \hfill
    \begin{subfigure}[b]{0.48\textwidth}
      \includegraphics[width=\linewidth]{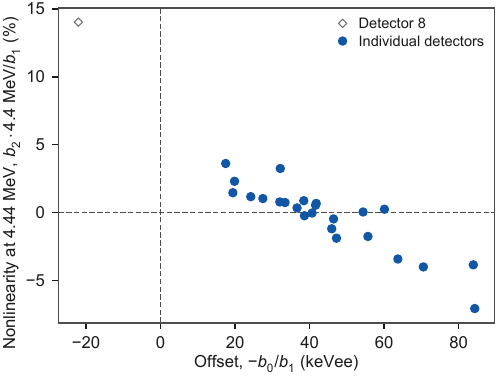}
      \caption{}
      \label{fig:offset_nonlinearity}
    \end{subfigure}
  \end{subcaptiongroup}
  \caption{Left: Relative energy resolution versus energy for each detector, from calibration fitting to the model in Equation~\ref{eq:res_term}. The $\gamma$-ray energies producing each calibration feature are shown as dashed vertical lines (displaying the median for the two $^{60}$Co gamma rays).
  Right: Calibration fit nonlinearity evaluated at 4.44 MeV AmBe calibration feature versus fit transformation offset for each neutron detector. }
  \label{fig:calib_summary}
\end{figure}

\begin{figure}
\centering
\includegraphics[width=0.5\linewidth]{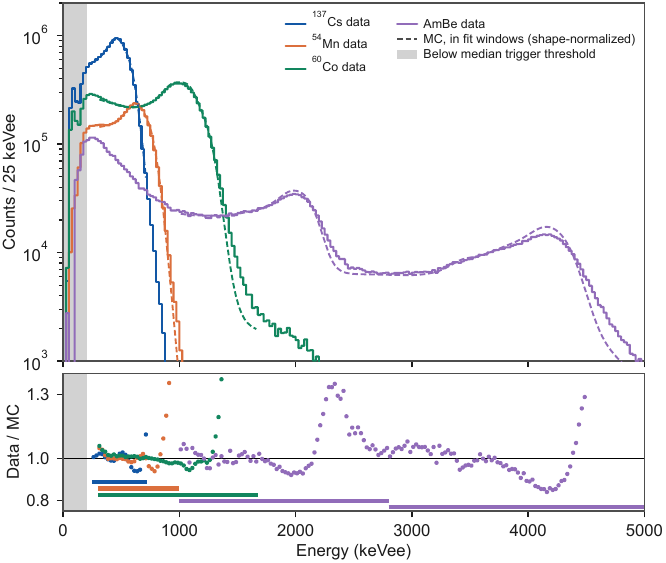}
\caption{Direct comparison (top) and spectrum ratio (bottom) between background-subtracted calibration spectra and \ac{MC}, across the detector array. \ac{MC} spectra have been normalized to contain the same number of counts as the data over each source's region of interest. The colored bars in the lower frame indicate the fit windows over which the MC comparison is plotted, and correspond to the same regions of interest as in Figures~\ref{fig:single_detector_calibration} and~\ref{fig:feature_agreement}.}
\label{fig:calib_spectra}
\end{figure}

Comparisons of $E_C$ and $E_W$ are shown across the detector array for all calibration features in Figure~\ref{fig:feature_agreement}. One neutron detector, detector 8, exhibits significantly worse energy resolution than the rest of the array. It also exhibits the most extreme nonlinearity and offset in its calibration coefficients as shown in Figure~\ref{fig:calib_summary}. As such, we remove it from subsequent array-wide results, comparisons, and combined spectra in this work due to its poor detector performance. This removal results in a decrease from 72\% to 68\% in the overall solid-angle coverage of the \ac{ND} array.

\begin{figure}
\centering
\includegraphics[width=0.5\linewidth]{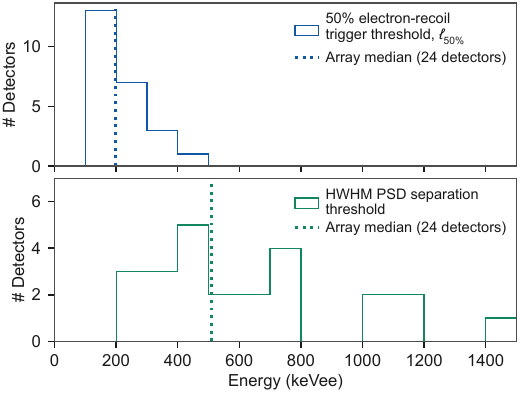}
\caption{Comparison of 60 ADC trigger thresholds (top) and PSD separation thresholds (bottom) across the neutron detector array.}
\label{fig:threshold}
\end{figure}

Following calibration, the distribution of fitted 50\% trigger thresholds are shown in Figure~\ref{fig:threshold}. The trigger threshold determines the energies above which energy depositions will be triggered and recorded by the ZLE firmware with greater than 50\% probability. We additionally define a PSD threshold as the energy at which the two FWHM-width NR and ER bands separate. Above the PSD threshold, the two distributions corresponding to ER and NR events may be resolved separately. Examples of these thresholds are shown for a reference neutron detector in Figure~\ref{fig:det_example}. Across the array, we find a median trigger threshold of 197 keVee, and a median PSD threshold of 510 keVee. Following energy-calibration, we prepare average nuclear-recoil and electron-recoil pulses by selecting events within 1 FWHM of each PSD band median over 2000--3000 keVee within AmBe data. Figure~\ref{fig:det_example} displays the average pulses, along with the short- and long-gate sum intervals for an example neutron detector, showing for equivalent-area pulses the substantially longer tail fraction exhibited by the nuclear-recoil events.

In Figure~\ref{fig:feature_agreement}, we compare the $\pm1\sigma$ spread in per-detector values across the array for the scaling comparisons of $E_C$ and resolution comparisons of $E_W$, and find both are compatible between data and \ac{MC} for all of our calibration features. We also compare the sum of counts in the spectrum over the feature regions of interest (ROIs) shown in Figures~\ref{fig:single_detector_calibration} and~\ref{fig:calib_spectra} with the expected counts from the calibration sources' certificate activity. We define $N_\text{ROI}$ as the total number of events within each spectrum's region of interest, including applying detector response effects for \ac{MC}. We summarize the closure between the observed and predicted counts from the sources' certificate activity in Table~\ref{tab:source_closure}. For all three $\gamma$-sources, we observe a slight deficit of roughly 5\% compared to source certificate expectations, against $\pm3\text{-}4\%$ source certifications. The AmBe features are both consistent with the manufacturer-stated uncertainty, which has a larger uncertainty of $\pm10\%$~\cite{nuclitec_AmBe_specsheet}.  As shown in Figure~\ref{fig:resolution}, excluding detector 8, we find a mean energy-resolution $\sigma(E)/E$ of $2.9\pm0.2\%$ at 4.44 MeV, quoting the statistics-weighted average over the array and associated standard error. Comparing the calibration offset, $-b_0/b_1 \approx E(\ell=0)$, and the non-linearity at our highest-energy feature, $b_2\cdot\text{4.44 MeV}/b_1$, across the array in Figure~\ref{fig:offset_nonlinearity} finds strong anticorrelation between the two terms. This could indicate either a shared physical origin for the effects, or just that the existing calibration range is unable to differentiate between the two plausible detector responses. Both effects are subdominant  to the linear $b_1$ coefficient over the range of calibration energies.

\begin{table*}
  \centering
  \caption{Calibration-source closure for each calibration $\gamma$-feature, and for the AmBe nuclear recoil spectrum. The closure is determined as the mean and standard-error-in-the-mean ratio between data and Monte Carlo, over the detector array. All AmBe features correspond to the same source and runs.}
  \label{tab:source_closure}
  \scriptsize
    \setlength{\tabcolsep}{6.5pt}

  \begin{tabular}{lcc}
    \toprule
    Calibration feature & Data/MC & Certificate activity \\
                        & closure & uncertainty \\
    \midrule
    $^{137}$Cs (662\,keV)          & $95.5 \pm 1.1 \% $ & $\pm 3\%$  \\
    $^{54}$Mn (835\,keV)           & $94.7 \pm 1.0 \%$ & $\pm 3\%$  \\
    $^{60}$Co (1.17, 1.33\,MeV)    & $94.7 \pm 0.5\% $ & $\pm 4\%$  \\
    AmBe (electron recoils, 2.22\,MeV)               & $100.2 \pm 1.3\%$ & $\pm 10\%$ \\
    AmBe (electron recoils, 4.44\,MeV)               & $99.2 \pm 2.1 \%$ & $\pm 10\%$ \\
    \midrule
    AmBe nuclear recoils             & $91.7\pm 3.0 \%$ & $\pm 10\%$ \\
    (0.2--9 MeVee, nominal quenching model)             &  & \\
    \bottomrule
  \end{tabular}
\end{table*}

\begin{figure*}
  \centering
  \begin{subcaptiongroup}
    \begin{subfigure}[b]{0.48\textwidth}
      \includegraphics[width=\linewidth]{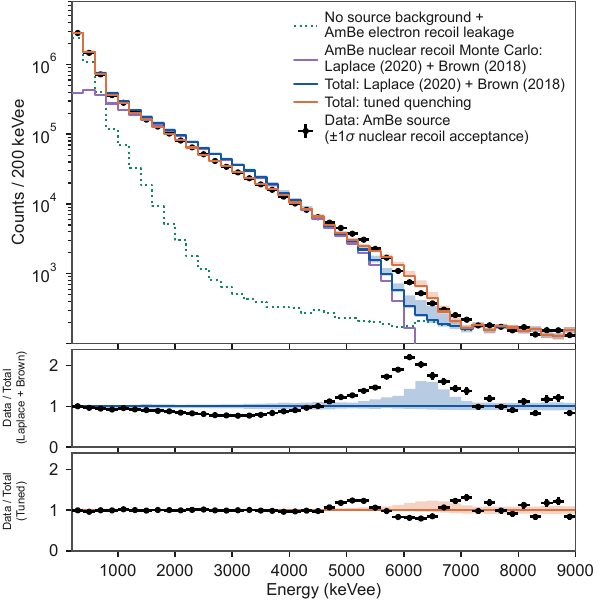}
      \caption{}
      \label{fig:AmBe_spec}
    \end{subfigure}
    \hfill
    \begin{subfigure}[b]{0.48\textwidth}
      \includegraphics[width=\linewidth]{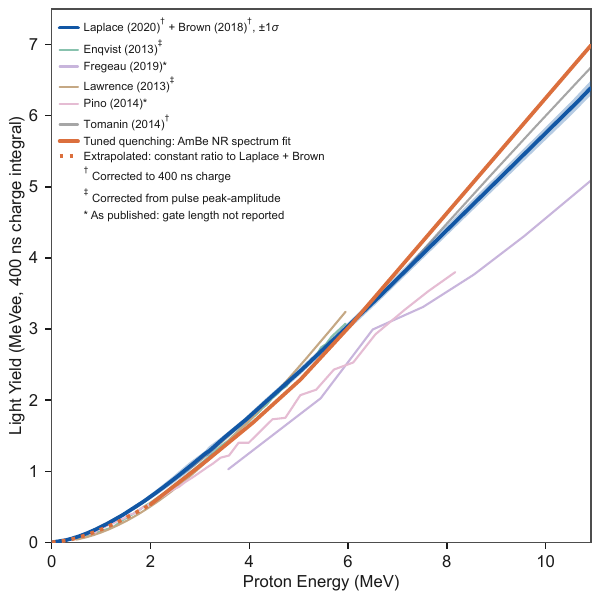}
      \caption{}
      \label{fig:light_curve}
    \end{subfigure}
  \end{subcaptiongroup}
  \caption{Left: Nuclear-recoil spectrum comparison between AmBe source data and \ac{MC} summed over all detectors, selected within $\pm1\sigma$ of the nuclear recoil PSD band. Spectra are displayed above an analysis threshold of 200 keVee. The data (black points) are shown without background subtraction, while the total-predicted spectrum (blue) includes the no-source background and leakage of electron-recoil events into the nuclear-recoil selections (dotted green), and AmBe \ac{MC} from the nominal quenching model (purple). The uncertainty range for the total predicted spectrum (shaded blue) includes the quadrature sum of statistical uncertainties on all spectrum components, quenching uncertainties coming from the nominal model, and varying the MC selection of mixed ER/NR events.  The total predicted spectrum using the tuned quenching model is shown in orange, with statistical and selection uncertainties shaded. Panels below the main figure display the ratio of the data to the total predicted spectrum for each of the nominal and tuned quenching models. Right: Quenched light yield versus true proton energy for EJ-309 scintillator. Values are shown from across the literature~\cite{ENQVIST201379,FREGEAU2019162301,LAWRENCE201321,PINO201479,TOMANIN201445}, with our nominal light yield model shown in blue~\cite{Laplace_2020,Brown:2018bwx}. The light yield tuned to the AmBe data is shown in orange. Published quenching curves have been corrected to match our 400 ns long charge integral using average pulse templates from our own data, where the published light-yield definition allows a direct conversion as described in the figure legend.}
  \label{fig:ambe_spec}
\end{figure*}

We compare the calibration spectra aggregated across the neutron detector array in Figure~\ref{fig:calib_spectra} with \ac{MC} normalized to the same integral as the data to examine shape agreement, including the trigger turn-on efficiency. We largely find good shape agreement across all the spectra. As seen in Figures~\ref{fig:single_detector_calibration} and~\ref{fig:calib_spectra}, we observe that the calibration spectra in data, particularly for the higher-energy features from the AmBe source, show a heavier upward tail and a reduced peak core than is described by the Gaussian resolution model. This could be due to incomplete modeling of non-uniform light collection within detector segments.

Following calibration of the electron-recoil band, we compare nuclear-recoil (NR) AmBe data and \ac{MC}, selecting events within $\pm1\sigma$ of the NR median for each channel. This requires an understanding of the recoil-energy-dependent quenching of proton light yield relative to electrons, due to the higher linear energy transfer of protons. Determining this quenching relation typically requires specialized measurements to determine the true recoil energy by using neutron time-of-flight~\cite{FREGEAU2019162301,LAWRENCE201321,TOMANIN201445} or by tagging the final-state neutron after a scattering event to kinematically determine the true recoil energy~\cite{Laplace_2020,Brown:2018bwx}. From the available literature on the quenching of the EJ-309 scintillator used in the \acp{ND}~\cite{Laplace_2020,Brown:2018bwx}, we adopt a nominal quenching model which uses the measurements from Ref.~\cite{Laplace_2020} for recoil energies below 3.18 MeV, and from Ref.~\cite{Brown:2018bwx} for higher-energy recoils.

In Figure~\ref{fig:AmBe_spec}, we compare our NR-selected AmBe data to a predicted spectrum with components including the background measured from a no-source calibration run, a data-driven estimate of leakage into the NR-accepted band from the tail of the ER distribution, and a \ac{MC} simulation of the AmBe source. We apply to this MC spectrum our energy-resolution model and our nominal literature quenching conversion, increased by 1.3\% as determined from our average pulse-templates to correct for our use of a longer pulse-charge sum over 400 ns (vs 300 ns in Refs.~\cite{Brown:2018bwx,Laplace_2020}) leading to slightly enhanced delayed charge-collection.  The resulting MC AmBe spectrum is normalized by the source's stated activity with $1\sigma$ NR acceptance. We add in quadrature uncertainties on the total predicted spectrum coming from Poisson count uncertainties on each spectrum component, $\pm1\sigma$ uncertainty in the NR quenching applied to \ac{MC} from literature~\cite{Brown:2018bwx,Laplace_2020}, and uncertainty on the difference between data and MC acceptance of events with both ER and NR energy depositions. Both the predicted and observed nuclear-recoil spectra are steeply falling with a similar magnitude; however, the observed and modeled spectra exhibit shape differences, and in particular, the data exhibits a harder slope. After integrating each detector's spectrum over the range displayed in Figure~\ref{fig:AmBe_spec} and subtracting the background and ER-leakage components, the observed nuclear recoil spectrum across the detector array shows $91.7\pm3.0\%$ of the counts expected from Monte Carlo with our nominal quenching model. The observed shape and closure discrepancies cannot be resolved by any of the other published quenching curves individually (corrected for our charge-sum length, or as-published), through an increase in modeled energy resolution for NR-type events, or through events from inelastic neutron interactions which can lead to events depositing energy both as electron recoils and nuclear recoils contemporaneously with an intermediate pulse shape.

In order to determine whether the endpoint differences could be explained by a quenching curve within the range of literature quenching curves, we perform a tune of the quenching light-yield curve to match our observed spectrum. We model the quenching-curve as a non-decreasing, convex function above 2 MeV which is fit to the observed spectrum using a binned-$\chi^2$, keeping the Monte Carlo normalization fixed to the source's stated activity. Given the steeply-falling AmBe spectrum, the spectrum normalization at higher energies is degenerate with the modeling of low-energy quenching, as events can be pushed below the analysis threshold if the low-energy quenching is fully left free. We extrapolate to below 2 MeV using the nominal literature quenching model, rescaled to match the tune's value at 2 MeV. By construction, this tune improves the shape agreement between the observed and modeled data across the whole range of the AmBe spectrum, so the post-tune agreement is not an independent check of the detector modeling. In Figure~\ref{fig:light_curve}, we compare our tuned quenching curve to values from the literature, applying corrections where possible to make a more direct comparison with the pulse charge integral duration of 400 ns, which we use in this work. We find that the tuned quenching curve is largely in agreement with the spread of values and extrapolated slopes coming from literature but deviates by more than published uncertainties from the nominal quenching model, particularly above 6 MeV recoil energy. Evaluated at 10 MeV recoil energy--slightly before the 11 MeV endpoint of the AmBe neutron spectrum--the tuned model requires an increase of roughly 9\% in light yield over the nominal model. This tune does not exclude all other explanations for the shape discrepancy between the data and the nominal quenching model \ac{MC}, such as our treatment of neutron transport within the experiment or the AmBe source itself, or our detector response model.

Our calibration procedure defines the detector thresholds, energy-scaling, pulse-shape discrimination selections and performance, and energy resolution model for our neutron detectors. Using the five electron-recoil calibration spectra arising from $\gamma$-rays with energies spanning 662 keV--4.44 MeV, our co-fit of our detector response model to data and Monte Carlo shows good agreement between peak widths and positions. Following calibration, we use twenty-four out of twenty-five installed neutron detectors, with the one excluded detector, detector 8, exhibiting significantly worse energy resolution performance than the rest of the array.  For the three $\gamma$-sources, we observe a slight 5\% deficit within the data as compared to Monte Carlo simulations normalized by source certificate activities. The higher-energy ER features from the AmBe do not show this deficit; however, its source normalization is less precise. In comparing the calibration data to Monte Carlo after applying our fitted resolution model for the higher-energy calibration features, we observe that counts within the feature peak are slightly overpredicted by Monte Carlo, and counts in the rightward tails are underpredicted. This suggests additional or asymmetric contributions to the energy-resolution model may be required to fully match the observed feature shapes. Within the nuclear-recoil AmBe spectrum, we observe moderate shape disagreement using our nominal model for nuclear-recoil quenching coming from measurements within the literature with corrections to match our charge-integral definition. Performing a tune for the quenching light-yield curve to fit to our observed spectrum produces a sensible light-yield curve when compared to the spread across quenching measurements in the literature, but this shape disagreement may be related to other modeling factors including particle transport or non-uniform light collection which cannot be easily distinguished. Overall, we find our description of calibration source radiation transport, detector calibration, and detector response modeling to be sufficient to support the identification and measurement of muon-catalyzed fusion events.

\subsection{Timing Corrections}

Data from all detectors are used together to construct and analyze fusion events. In particular, coincidences between particle hits in EDs and NDs are used to construct decay electron candidates.  Additionally, NDs need to be time-aligned with respect to each other. In order to study the time offsets between EDs with NDs and NDs with NDs, timing studies were performed using empty cell data, which had an incoming muon beam but no \ac{DD} or \ac{DT} mixture, and therefore no fusion.  Detected particles were primarily decay electrons originating from the muon beam, as well as some population of cosmic rays.
\begin{figure*}
    \centering
    \includegraphics[width=\linewidth]{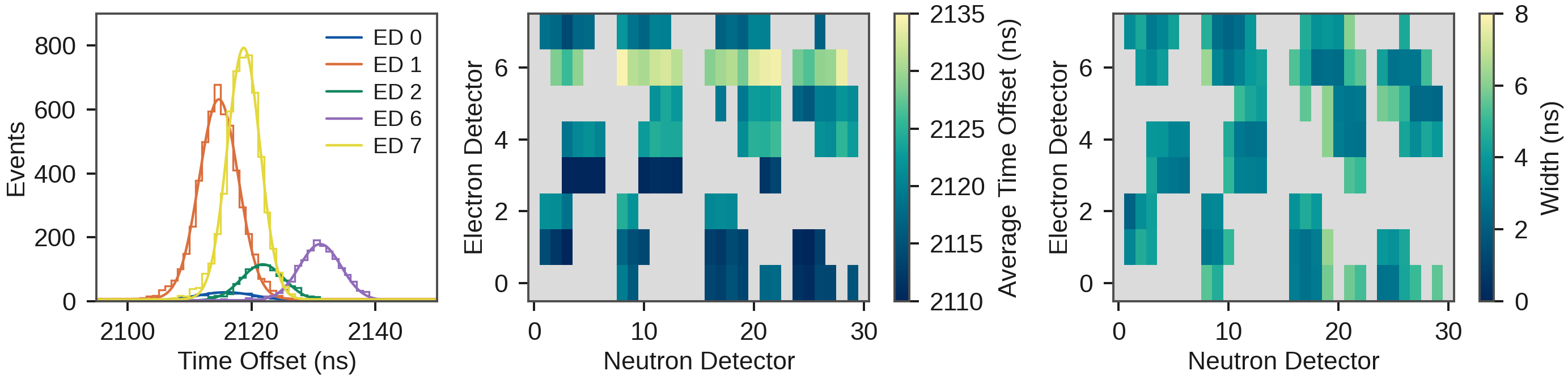}
    \caption{ED-ND time synchronization.  Left: sample ED-ND time difference histograms for ND 9. Gaussian fits to the time differences are shown.  Offsets are $\approx$2100 ns due to the pre-trigger digitization window for ZLE as well as trigger latency and other factors.  Center: The mean offset for all valid pairs of EDs and ND (pairs with histogram peaks above a threshold).  Right: Gaussian widths for all valid pairs of EDs and ND.}
    \label{fig:ED_ND_sync}
\end{figure*}

Because the \acp{ED} and \ac{EMD} run on DPP-PSD firmware and the \acp{ND} run on ZLE firmware, there is an inherent time offset between the \ac{ED} and \ac{ND} hits.  Specifically, the \ac{EMD} trigger results in digitization of the \ac{ND} trace 1904 ns before the trigger.  Further, there is a 200 ns offset due to trigger latency, resulting in about a 2104 ns offset between \acp{ED} and \acp{ND} without including pulse-shape differences, cable length, or particle flight time.  Additionally, because the run-start logic runs on a clock with a 16 ns period, any digitizer may be offset by 16 ns from any other digitizer, and these offsets vary when a new run begins. The ZLE trigger also runs on a clock with a 16 ns period, resulting in potential 16 ns offsets between the ZLE boards (board 0 and board 1) every time they receive a trigger from the injected trigger or the entry detector.  Therefore, multiple levels of timing corrections were required: run-by-run and event-by-event.

First, the ZLE digitizers were corrected by subtracting the trigger time tags for each event.  This removes the event-by-event trigger-related offset but leaves a constant offset per run, due to the run-start clock.  This offset is measured using the injected-trigger events in each run by taking the median arrival time of the injected trigger in each board during that run.  Board 1 is then corrected to have the same timing as board 0 by using both the trigger time tag offset and the constant offset.  The ED-ND and ND-ND time corrections are then constructed using this board-0-corrected time.

Since the EDs were operated in DPP-PSD mode, each ED hit had a single time associated with it.  NDs were operated in DPP-ZLE mode, resulting in full digitized waveforms.  Therefore, a peak-finding algorithm was applied to the ND traces, and the differences between all ED hits and all ND peaks in an event (triggered by a particle passing through the EMD) were recorded.

The results of this synchronization procedure can be seen in Figure \ref{fig:ED_ND_sync}.  The panel on the left shows sample time difference distributions for a sample ND, detector 9.  Not all ED-ND combinations are geometrically possible from a decay electron originating inside the cell; this time synchronization procedure gives an empirical measurement of which combinations are possible from a decay electron.  A Gaussian function with a constant offset has been fit to each distribution.  The average time offset of 2120 ns is an empirical measurement of the time offset between ED hits and coincident ND peaks and includes the 1904 ns pre-trigger window, the 200 ns trigger latency, the pulse rise-time (since the \ac{ED} time corresponds to triggering on the leading edge), any cabling offsets, and the flight time between the \acp{ED} and \acp{ND}.

The panel in the center shows the means of the Gaussian distributions applied to all combinations of EDs and NDs with a correlation peak above a threshold.  The panel on the right shows the Gaussian width of each distribution, which ranges from about 2--6 ns and is relatively consistent between detector pairs.  This establishes the timing synchronization that is possible when comparing times from EDs and NDs, accounting for flight-time, detector pulse shapes, and digitizer timing.  Additionally, the timing offset between ED and ND hits is energy-dependent due to the use of leading-edge discrimination to trigger ED events.  This contributes to the width of the ED-ND distributions.  The ED-ND time difference distributions are generated for every run and corrected for 16 ns offsets compared to a reference run.

\begin{figure*}
    \centering
    \includegraphics[width=\linewidth]{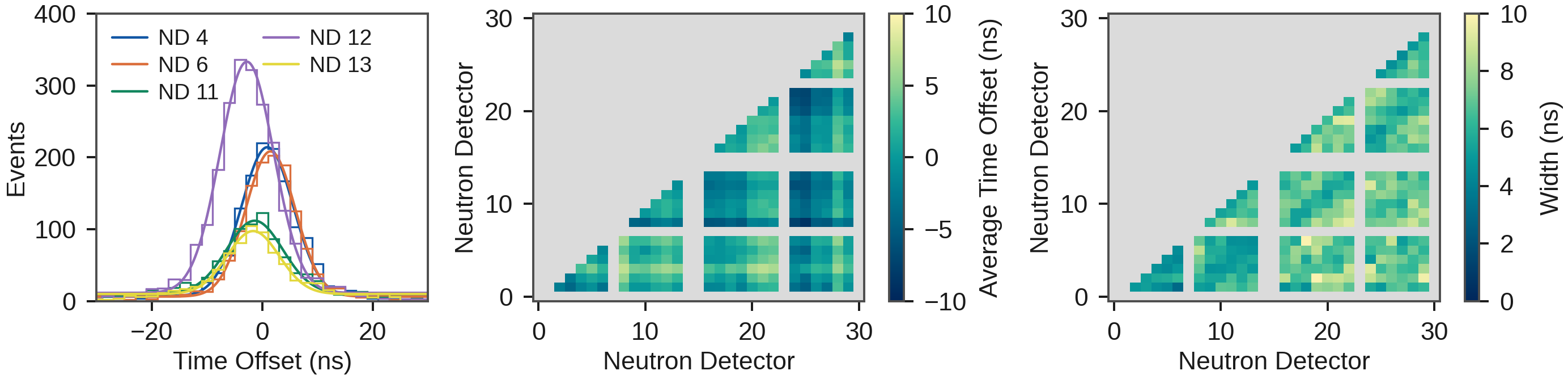}
    \caption{ND-ND time synchronization.  Left: Sample ND-ND time difference plots for ND 5.  Note that not all pairs are shown.  Center: The mean offset for all pairs of NDs.  Right: Gaussian widths for all pairs of NDs.}
    \label{fig:nd_nd_time_sync}
\end{figure*}

A similar procedure was performed for combinations of NDs.  Empty cell data were also used to avoid the inherent time coincidence caused by fusion neutrons.  Because a decay electron originating at the center of the cell could not generate a coincidence in multiple NDs due to geometry, cosmic rays were used to perform time synchronization instead.  The results of the ND-ND time synchronization can be seen in Figure \ref{fig:nd_nd_time_sync}.  The panel on the left shows example time difference histograms for ND 5, while the center and right panels show the average time offset and Gaussian width, respectively.  The gray rows and columns where ND information is missing indicate digitizer channels that were not used.  Due to the use of cosmic rays to perform the synchronization, all combinations of NDs are possible.  The panel on the left only includes a selected set of distributions for ND 5.  The absolute value of the time offset between NDs, which incorporates effects from particle flight time and detector response was less than 10 ns.  The width of the distributions ranged from about 3 to 10 ns.  The distributions are not significantly wider when comparing NDs on two different digitizers, suggesting that the various offsets between ZLE digitizers have been sufficiently corrected.

\section{Event Selection Across Detector Systems}\label{sec:event_selection}

\begin{figure}
\centering
\includegraphics[width=0.7\linewidth]{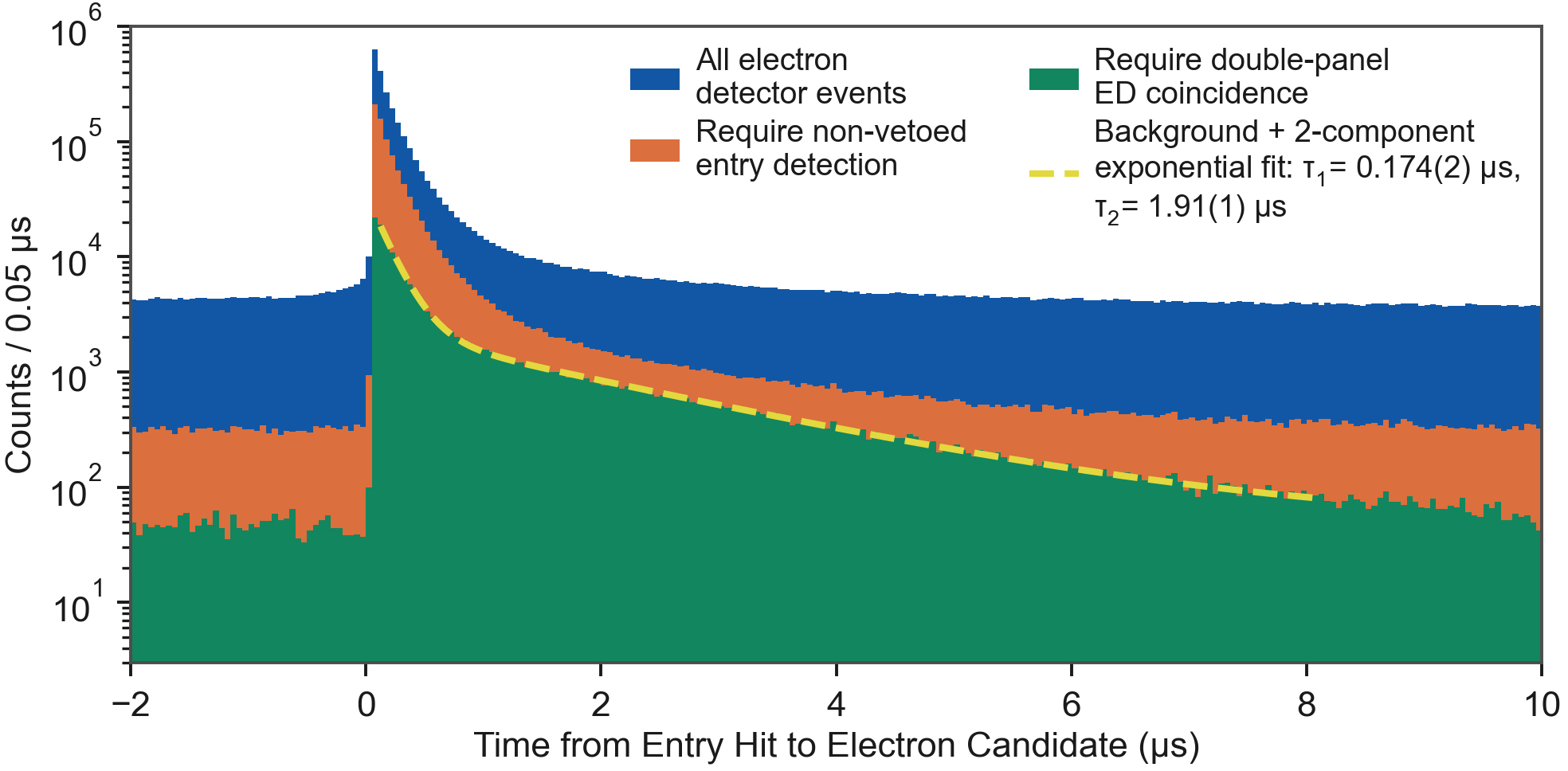}
\caption{Muon lifetime spectrum determined from the time-difference between \ac{EMD} hits and electron candidate events, showing all selected events (blue), application of entry-veto cuts (orange), and additionally requiring a double-panel coincidence on the electron-candidate event (green). The double-panel distribution is fitted to a flat-background along with short- and long-exponential lifetime components.}
\label{fig:electron_time}
\end{figure}

By combining signals from across the various detector systems, the MuFusE experiment is able to select for muon events of interest within the apparatus. In Figure~\ref{fig:electron_time}, we show the time distribution from \ac{ED} hits to the nearest trigger generated by the \ac{EMD} during a muon-beam run collected with a DT-filled diamond anvil cell, applying various cuts across the muon detectors and \acp{ED}. All distributions show a clear time-correlated excess of \ac{ED} events from muon decay following arrivals into the apparatus.  Events on the \ac{ED} which do not arise from the same muon which triggered the closest \ac{EMD} hit will be uncorrelated in time, appearing as a flat background component within the time spectrum. We are able to reduce this uncorrelated background first by reducing multiple-muon occupancy within the apparatus by vetoing events which have any additional \ac{EMD} or double-panel \ac{RVMD} hits within $\pm 10 $ \textmu s of the primary entry detection. The muon beam rate was selected to approximately maximize the rate of non-vetoed entry triggers for a nominal \ac{HIPA} beam current of 2.2 mA based on this veto-window and the roughly 5:1 ratio of hits received by the \ac{RVMD} to the \ac{EMD}. The background can be suppressed further with respect to the signal by requiring a double-panel \ac{ED} coincidence, since true decay electrons are more likely to generate a double coincidence. The resulting muon lifetime distribution shows two clear components from muons stopping within the experiment. The fast component arises from the negative muons stopping in higher-$Z$ materials which comprise the structure of the diamond anvil cell seats and housing, such as molybdenum and iron~\cite{measday_2001}. The slower component, closer to the free-muon lifetime, comes from muons which stop in lower-$Z$ materials such as the hydrogen mixture itself or carbon within the diamond anvils~\cite{suzuki_1987, measday_2001}.

\subsection{Observation of Deuterium-Deuterium Fusion}
Beam data was collected from a diamond anvil cell filled with a deuterium mixture. This fill occurred during commissioning of the DAQ systems, resulting in two differences with respect to the nominally described data acquisition configuration:
\begin{itemize}
    \item A temporary mis-wiring of the \ac{RVMD} detector led to only 1 of the 2 readout boards being properly connected. As such, each \ac{RVMD} panel was only observed by one readout channel. The two live \ac{RVMD} channels were coincidenced at the board level for the duration of this sample compression.
    \item Three neutron detectors were disconnected from the ZLE readout firmware and instead were read out by DPP-PSD firmware. We do not describe their integration with the ZLE-readout channels in this work. 
\end{itemize}

The combination of the small sample volume and the slow cycling rate for muon-catalyzed deuterium-deuterium (DD) fusion means that various event-selection cuts must be applied to observe DD-fusion neutron candidates. First, we select ZLE acquisitions which are triggered by the \ac{EMD}. We apply the entry-detector anti-coincidence cut described above, demanding no additional \ac{EMD} or two-panel \ac{RVMD} hit within $\pm10$ \textmu s to avoid background or decay-electron misattribution from having more than one muon within the apparatus at a time. We then look for double-panel \ac{ED} decay-electron candidates in the 10 \textmu s following a non-vetoed \ac{EMD}, and select \ac{ND} hits occurring after the triggered \ac{EMD} detection and at least 100 ns before the decay-electron candidate. By demanding the observation of a decay-electron candidate, we can suppress backgrounds induced by high-energy neutrons which can be produced from muon-capture onto nuclei. The 100 ns cut-off prior to the observation of the decay-electron candidate avoids the selection of backgrounds induced by the decay-electron itself within the neutron detectors.

\begin{table*}
  \centering
  \caption{Summary of selection statistics for the DD-filled (150\,K) and empty-cell data.}
  \label{tab:dd_selection}
  \scriptsize
    \setlength{\tabcolsep}{12pt}

  \begin{tabular}{lrr}
    \toprule
                                       & DD-filled cell (150\,K) & Empty cell \\
    \midrule
    Run time (s)                      & 10{,}456        & 12{,}827 \\
    ZLE triggers                       & 89{,}017{,}218 & 107{,}182{,}384 \\
    Non-vetoed entry triggers          & 33{,}085{,}584  & 40{,}034{,}370 \\
    Decay-electron candidates          & 888{,}085       & 988{,}728 \\
    DD ROI events (detector 16)      & 2129     & 526 \\
    \bottomrule
  \end{tabular}
\end{table*}

\begin{figure*}
\centering
\includegraphics[width=\linewidth]{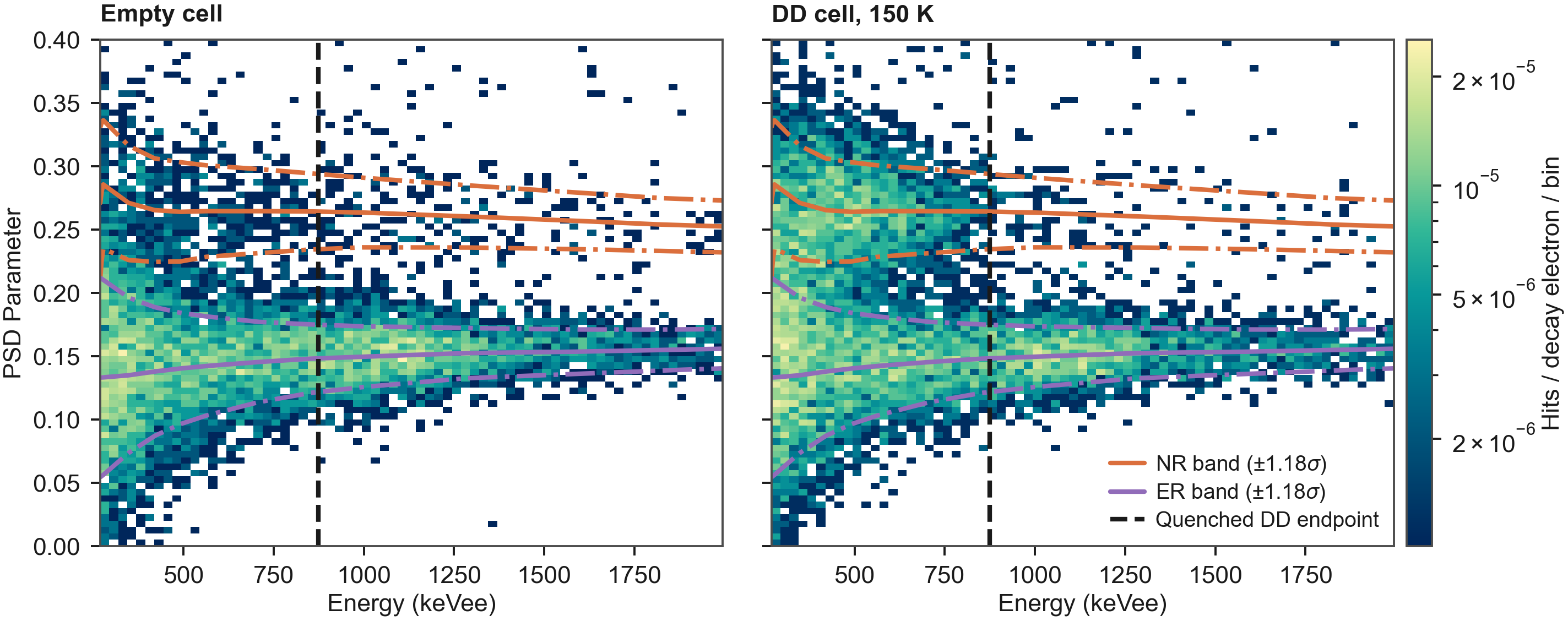}
\caption{Two-dimensional histograms showing the PSD parameter versus energy for hits passing event selection cuts to be associated with a good decay-electron candidate from neutron detector 16. Hits are shown above detector 16's PSD threshold of 270 keVee and have been normalized by the number of decay-electron candidates.  The data on the left corresponds to an empty cell configuration, and the data on the right corresponds to a DD-filled cell at 150 K compressed to a density of 1.85 LHD. Median and one-FWHM acceptance bands ($\pm1.18\sigma$) are shown for nuclear-recoil and electron-recoil hits, determined from AmBe calibration data. The dashed line marks the expected quenched endpoint from literature~\cite{Brown:2018bwx,Laplace_2020} of 874 keVee for DD-neutron-induced nuclear recoils.}
\label{fig:DD_2D}
\end{figure*}

\begin{figure*}
\centering
\includegraphics[width=\linewidth]{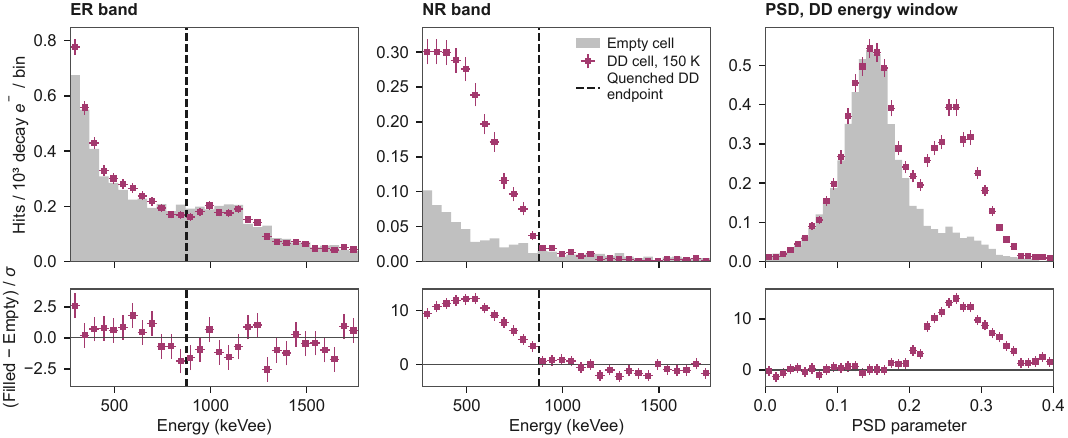}
\caption{One-dimensional histograms showing projections from Figure~\ref{fig:DD_2D}, comparing hits within neutron detector 16 from an empty (shaded gray) and DD-filled (magenta points) cell normalized by the respective number of observed decay-electron candidates. Left: Energy distribution selected from the one-FWHM electron recoil band. Middle: Energy distribution selected from the one-FWHM nuclear recoil band. Right: PSD distribution of events with energy between 270 keVee--874 keVee. Residuals comparing the normalized empty and DD-filled cell data are shown below each histogram. The DD-filled data shows a clear excess of nuclear-recoil candidates compatible with DD fusion neutrons.}
\label{fig:DD_marginals}
\end{figure*}

Deuterium-deuterium fusion neutrons can elastically scatter off of protons within the liquid scintillator, producing nuclear-recoil hits within the liquid scintillator with up to 2.45 MeV of recoil energy. This method probes the helium-3/neutron-yielding final state of DD fusion; the alternative proton/triton fusion products both stop within the sample and anvil cell. To look for such signals of DD muon-catalyzed fusion, we focus on neutron detector 16, which has the best-performing PSD threshold (i.e. the lowest, out of the channels read out with the ZLE firmware for this compression), and we examine \ac{ND} hits from events passing our selection cuts described above. Without these selection cuts, the DD signal cannot be observed above backgrounds from muon-capture or multiple-muon occupancy, particularly given the low fraction of muons which stop in the small sample. The beam run duration and event-selection statistics are shown in Table~\ref{tab:dd_selection} for data collected from a DD-filled cell at a temperature of 150 K compressed to 1.85$\times$ liquid-hydrogen density (LHD), and reference empty-cell data collected after the sample was released and evacuated from the apparatus. In Figure~\ref{fig:DD_2D}, we present two-dimensional histograms showing the PSD parameter versus energy for hits in detector 16 passing event selections for the empty and DD-filled cell. Figure~\ref{fig:DD_marginals} displays marginal histograms from Figure~\ref{fig:DD_2D}, where counts from the empty and DD-filled cells have each been normalized by the number of observed good \ac{EMD} triggers associated with a decay-electron candidate. Figures~\ref{fig:DD_2D} and~\ref{fig:DD_marginals} show a clear excess of nuclear-recoil events up to the quenched DD-recoil endpoint of 874 keVee. This excess remains consistent with DD fusion if we instead use the quenching model tuned to the AmBe calibration data, which slightly decreases the expected endpoint to 775 keVee. 

We define a region of interest for DD fusion neutron candidates by selecting events consistent within 1 FWHM ($\pm1.18\sigma$) of the nuclear-recoil PSD band, with energies from the PSD threshold of 270 keVee up to the quenched DD endpoint of 874 keVee. Normalizing by the number of selected decay-electron candidates,  within this region of interest for detector 16 alone we observe an excess of $1657\pm51$ counts for the DD-filled data over the empty cell data. This constitutes an observation of deuterium-deuterium muon-catalyzed fusion within our diamond anvil cell.

\subsection{Observation of Deuterium-Tritium Fusion}
\begin{figure}
\centering
\includegraphics[width=0.5\linewidth]{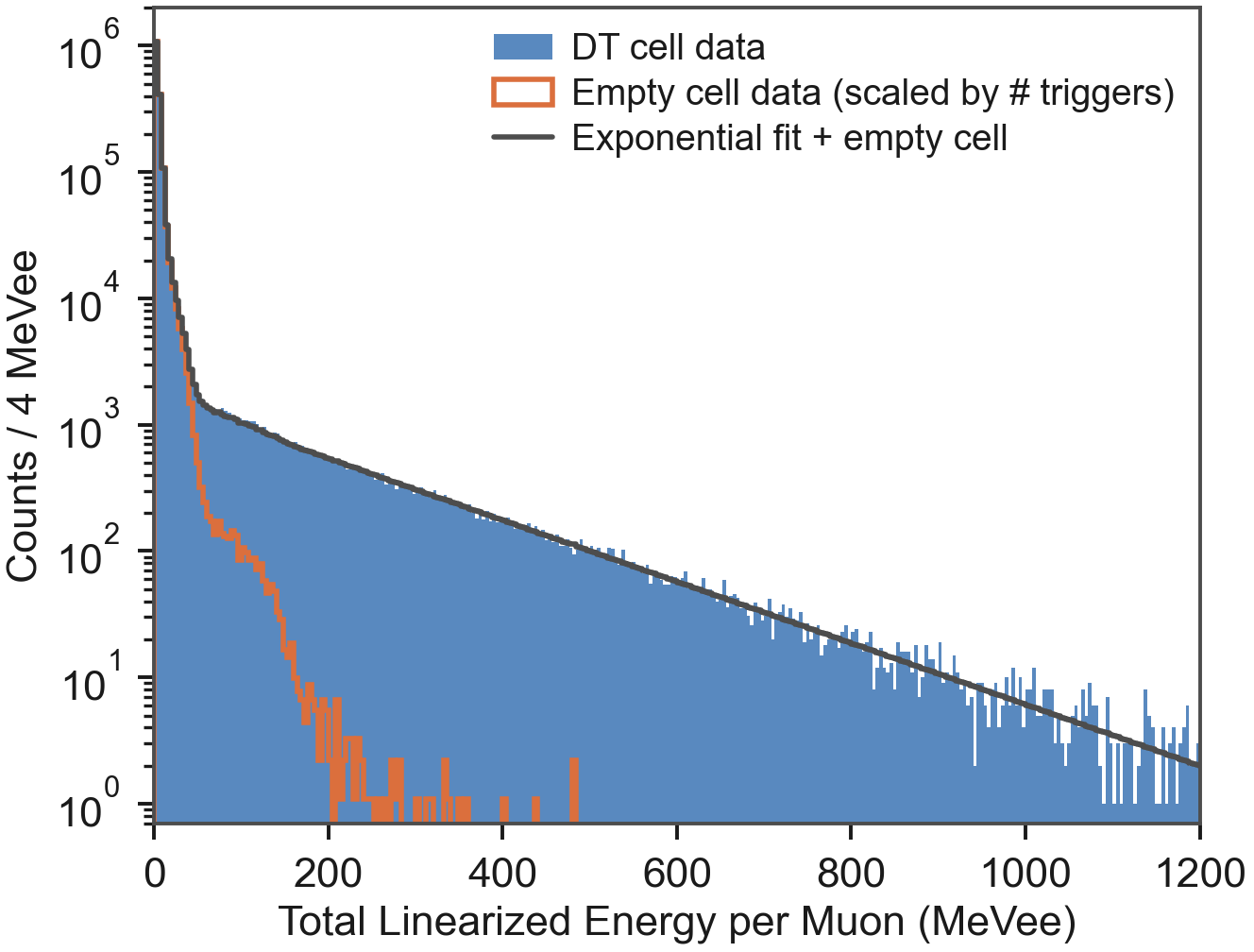}
\caption{Distribution of total linearized energies detected across the neutron detector ball per \ac{EMD} triggered event, for both a diamond anvil cell run filled with DT-mixture (blue) and an empty-cell run (orange) scaled to the equivalent number of triggers. The DT-filled run was collected at a sample temperature of 25 K compressed to $1.9\times$ liquid-hydrogen density (LHD), and exhibits a substantial excess of high-energy events, falling roughly exponentially with total energy, attributed to the DT muon-catalyzed fusion cycle.}
\label{fig:energy_distribution}
\end{figure}

With the MuFusE diamond anvil cell filled with a deuterium-tritium (DT) mixture, clear evidence of muon-catalyzed fusion may be identified from the total amount of energy detected by the neutron detector array summed over the whole ZLE acquisition window. In Figure~\ref{fig:energy_distribution}, we show the distribution of total linearized energies per event for a DT-filled and empty cell. The total linearized energy is an approximation which excludes each detector's $b_2$ term, making it independent of the specific pulse occupancy within the waveform and linear with respect to total ADC sum and duration. Extrapolating our detector calibrations to the 8.6 MeVee quenched recoil-spectrum endpoint expected from 14.1 MeV DT fusion neutrons, we find that this approximation can bias energy estimation by between $-14\%$ and $+7\%$, with an array-median bias of $+1\%$ at 8.6 MeVee. In future work, we will consider the nonlinear summation of full fusion waveforms and the systematics incurred by calibration extrapolation and linearization. The DT-filled cell shows an additional exponential component associated with the deuterium-tritium muon-catalyzed fusion cycle, with a substantial excess in total events over that observed in the empty-cell data.

\begin{figure*}
\centering
\includegraphics[width=\linewidth]{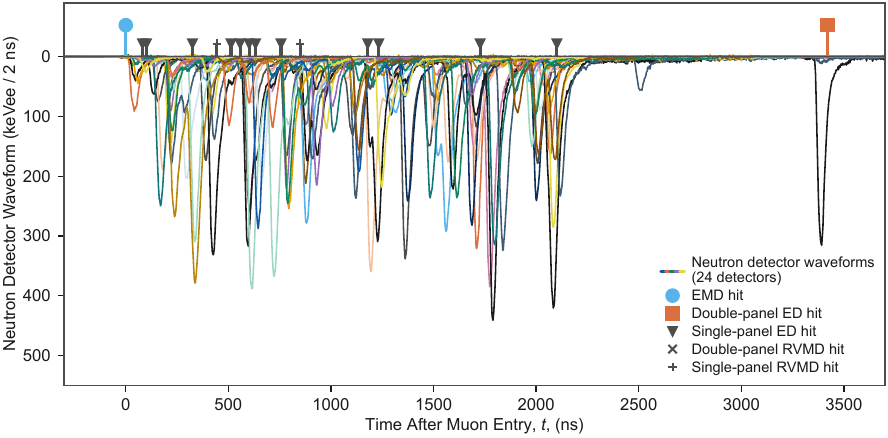}
\caption{An example muon-catalyzed fusion event across the detector systems, from a DT-filled diamond anvil cell at 25 K compressed to a density of 1.9 LHD. The event shows a muon entering the hydrogen sample (blue EMD hit), fusion activity recorded by the neutron detector array (multicolor waveforms), followed by the detection of a muon-decay electron (orange double-panel ED hit). Neutron detector waveforms are scaled from digitizer ADC to approximately keVee by each detector's $b_1$-term, and are shown overlaid for each channel in the array. Hits on the other detector systems are shown as stems above the neutron-detector traces, exhibiting a triggering \ac{EMD} event from a muon entering the cell, single-panel events induced on the \ac{RVMD} and \acp{ED} from fusion products, and a double-panel \ac{ED} decay-electron candidate occurring after fusion has stopped. The event records a total linearized energy of 640 MeVee across the neutron detector array, with 16 MeVee associated with the decay-electron candidate. The event has been time-aligned such that the \ac{EMD} trigger event occurs at $t=0$. Note that the linearized energy recorded by the neutron detector array is not one-to-one with respect to the total energy of neutrons emitted during fusion, as fusion products may interact in passive components or carry energy away from the detector array.}
\label{fig:example_fusion}
\end{figure*}

In Figure~\ref{fig:example_fusion}, we display a trace of a muon-catalyzed fusion event across the detector systems from a DT-filled cell. The displayed event shows activity from fusion products being detected across the neutron detector array following detection and trigger-generation on the \ac{EMD} from the muon entering the cell. The event recorded 640 MeVee of linearized energy across the NDs, in excess of the highest-energy background event observed within the reference empty-cell dataset. Pulse pileup is frequent on the neutron detectors from the abundant fusion neutron emission over the event. Multiple single-panel hits can be seen on the \ac{RVMD} and \ac{ED}s during fusion, highlighting that the detectors' double-panel design can help reject false-positive signals in each detector system by demanding coincident hits.  Fusion activity stops, presumably due to the muon becoming stuck to a final-state $\alpha$-particle, and a short duration later a decay-electron candidate is detected as a three-fold coincidence across both panels of an \ac{ED} along with a backing neutron detector. This demonstrates the successful measurement of a DT muon-catalyzed fusion event from start-to-finish with the MuFusE detector suite. During the 2025 MuFusE beam period, we collected more than $5\times 10^6$ such fusion events from muons stopping within a DT-filled diamond anvil cell under various experimental conditions. Analysis of these fusion events is underway to determine the cycling rate and sticking fraction parameters of the muon-catalyzed fusion cycle.

\section{Conclusion}
We present the design of a set of muon, electron, and neutron detectors capable of measuring \acl{DD} and \acl{DT} fusion in a \acl{DAC} at the \textpi{}E1 beamline at the \acl{PSI}.  The detector suite was integrated with a modern \ac{DAQ} system enabling digitization of full \ac{ND} waveforms, allowing for the entire fusion event to be visualized.  This is an improvement over historical experiments, which operated in neutron counting mode or had limited waveform digitization only.  Full waveform digitization will be essential for future analyses of fusion yield.  Additionally, electron and neutron detectors provided high geometric coverage surrounding the \ac{DAC}, which was especially essential for measuring the \ac{DD} fusion signal above the background.

The muon, electron, and neutron detectors were characterized during a beam period at \ac{PSI} in 2025.  The neutron detectors were calibrated with four radioactive sources and compared with Geant4 simulation, demonstrating an array-mean energy resolution of 2.9 $\pm$ 0.2\% at 4.44 MeV.  This calibration will be essential when evaluating the fusion yield in future physics analyses.  Further, we established that the detectors can be time-aligned with Gaussian widths of 2--10\,ns.  This time alignment will permit future analyses of coincidences between multiple detectors, and it demonstrates that all detectors can be operated together to record a fusion event.

Finally, we present observation of \ac{DD} and \ac{DT} muon-catalyzed fusion in our experiment.  Since the \ac{DD} signal is relatively small compared to the background, all detector systems are required to separate the signal from the background.  We additionally observed \ac{DT} fusion, demonstrating our ability to digitize neutron detector waveforms in high-density experimental conditions, which will give new insight into the \ac{DT} fusion process.  The detector characterization and calibration measurements will be essential inputs into future physics analyses to determine the fusion yield and cycle-rate parameters of muon-catalyzed fusion in a diamond anvil cell at novel experimental conditions.

\section*{Acknowledgments}

The information, data, or work presented herein was funded in part by the Advanced Research Projects Agency-Energy (ARPA-E), U.S. Department of Energy, under Award Nos. DE-AR0001271 and DE-AR0001163. The views and opinions of authors expressed herein do not necessarily state or reflect those of the United States Government or any agency thereof. We wanted to thank the program management staff, including S. Hsu, A. Diallo, L. Chatterjee, C. Nell, C. Nehrkorn, M. Handley, S. Wurzel, H. Jackson, R. Wineburg, and J. Patel.

We wanted to thank investors and advisors, including S. Gorbunov, W. Lau, G. Vlachos, C. Kolster, C. Dumas, C. Sacca, E. Helfgott, T. Alberton, K. Anson, S. Bakalar, C. Shapiro, I. McKay, F. Nivi, B. Hall, N. Ravikant, M. Sweeny, M. Chase-Levy, R. Surati, A. Volpe, and N. Heffron.

The work has made use of facilities including the $\pi$E1 beamline of the High Intensity Proton Accelerator at the Paul Scherrer Institute, the test beam facility at Fermilab, the Laboratory for Laser Energetics at the University of Rochester, Industry Lab, The Engine, and the laboratories at York College and at the Massachusetts Institute of Technology. We thank the Paul Scherrer Institute for excellent beam delivery to our experiment. We wanted to thank the laboratory directors and scientific advisors including K. Kirch, A. Amato, P. Kammel, M. Hildenbrandt, L. Pedrazzi, S. Harzmann, M. Tisi, P. Meyer, J. Lykken, A.J. Meyer, J. McDaniel, R. Scuzzarella, I. Silvera, C. Hulbert, U. Schroder, D. Newburg, J. Scholvin, K. Broderick, S. Hudson, V. Glebov, J. Jacobson, C. Forrest, N. J. L. MacFadden, and R. Buxbaum.

We additionally thank all the support staff at all the institutions which have helped us. We thank all the staff at PSI for helping with the logistics, installation, integration, and repair of various parts of our experiment. Furthermore, we thank K. Fanning and N. Newburg at Acceleron Fusion, J. Steve at Torion and Tritium Solutions, A. Van Loon at PSI, and M. Alvord.

We thank J. Clecker, C. Hulbert, and C. Maxwell of Eljen for their expert guidance in selecting and working with detector materials.

O. E. was supported by the Helen Diller Quantum Center.

This material is based upon work supported by the Department of Energy (National Nuclear Security Administration) University of Rochester “National Inertial Confinement Fusion Program” under Award No. DE-NA0004144.

This work was produced in part by Fermi Forward Discovery Group, LLC under Contract No. 89243024CSC000002 with the U.S. Department of Energy, Office of Science, Office of High Energy Physics. Publisher acknowledges the U.S. Government license to provide public access under the DOE Public Access Plan.

This report was prepared as an account of work sponsored by an agency of the United States Government. Neither the United States Government nor any agency thereof, nor any of their employees, makes any warranty, express or implied, or assumes any legal liability or responsibility for the accuracy, completeness, or usefulness of any information, apparatus, product, or process disclosed, or represents that its use would not infringe privately owned rights. Reference herein to any specific commercial product, process, or service by trade name, trademark, manufacturer, or otherwise does not necessarily constitute or imply its endorsement, recommendation, or favoring by the United States Government or any agency thereof. The views and opinions of authors expressed herein do not necessarily state or reflect those of the United States Government or any agency thereof.

\section*{Declaration of generative AI and AI-assisted technologies in the manuscript preparation process}
During the preparation of this work, the authors used Anthropic's Claude and Claude Code (models Opus 4.8--5.5 and Fable 5.0--5.2) to assist with developing, writing, and editing code used for data analysis and simulation. The authors also used Claude for editing and minor rewording of the manuscript text. After using these tools, the authors reviewed and edited the content as needed and take full responsibility for the content of the published article.

\printcredits

\ifarxiv
    \renewcommand\bibsection{\section*{\refname}}
\fi
\bibliographystyle{elsarticle-num}
\bibliography{mufuse-detectors}

\end{document}